\documentclass[12pt]{article}
\usepackage[dvipsnames]{xcolor}
\usepackage[a4paper,left=1.8cm,right=1.8cm,top=1.8cm,bottom=1.8cm]{geometry}
\usepackage{setspace}
\usepackage{placeins}
\usepackage[normalem]{ulem}
\usepackage{subcaption}
\usepackage{graphicx, booktabs, multirow, tabularx} 
\usepackage{amsmath,amssymb,amsfonts, amsthm, mathrsfs}
\usepackage{algorithm}
\usepackage{algpseudocode}
\usepackage{tikz}
\usepackage[round,authoryear]{natbib}
\usetikzlibrary{arrows.meta, positioning, calc}
\usepackage{soul,lineno,microtype}
\graphicspath{{application/}{simulation/}}

\newtheorem{definition}{Definition}
\newtheorem{proposition}{Proposition}

\newtheorem{assumption}{Assumption}
\newtheorem{theorem}{Theorem}
\newtheorem{lemma}{Lemma}

\usepackage[colorlinks=true, citecolor=blue, linkcolor=blue, urlcolor=blue,
breaklinks=true]{hyperref}
\definecolor{darkblue}{rgb}{0,0,.6}
\hypersetup{citecolor=darkblue,linkcolor=darkblue,urlcolor=darkblue}

\title{Forecasting Network-Linked Functional Time Series}
\date{}
\author{\small Wenjun Yang \qquad Haixu Wang \\
\small Department of Mathematics and Statistics, University of Calgary \\
\small Han Lin Shang \\
\small Department of Actuarial Studies and Business Analytics, Macquarie University \\
\small Jingjing Wu \\
\small Department of Mathematics and Statistics, University of Calgary
}

\begin{document}
\maketitle

\begin{abstract}
Functional time series often arise in network-linked settings. A representative example is the collection of age-specific mortality curves observed over time across geographically connected regions. Each region corresponds to a node in a graph, and connections between neighboring regions represent potential dependence in the mortality patterns. We refer to collections of functional time series connected through a graph as network-linked functional time series. Existing forecasting methods, however, typically either ignore the network structure or are not designed for functional observations on a graph. To address this, we develop a graph-temporal functional additive model (GTFAM) that combines a within-node temporal component with a cross-node graph component to forecast future functional observations. Regularization encourages the two components to capture distinct predictive information. We study the finite-sample properties of the proposed estimator by establishing an estimation error bound. Under suitable assumptions, this bound decreases as the number of forecast time points increases. Simulation studies show that GTFAM improves forecasting accuracy relative to several benchmarks. In an application to Japanese prefecture-level age-specific mortality data, the model achieves competitive forecasting performance while providing an interpretable decomposition.

\vspace{.1in}


\end{abstract}

\newpage

\section{Introduction}\label{sec:intro}

\begin{figure}[!htb]
\centering 
\includegraphics[width=0.95\textwidth]{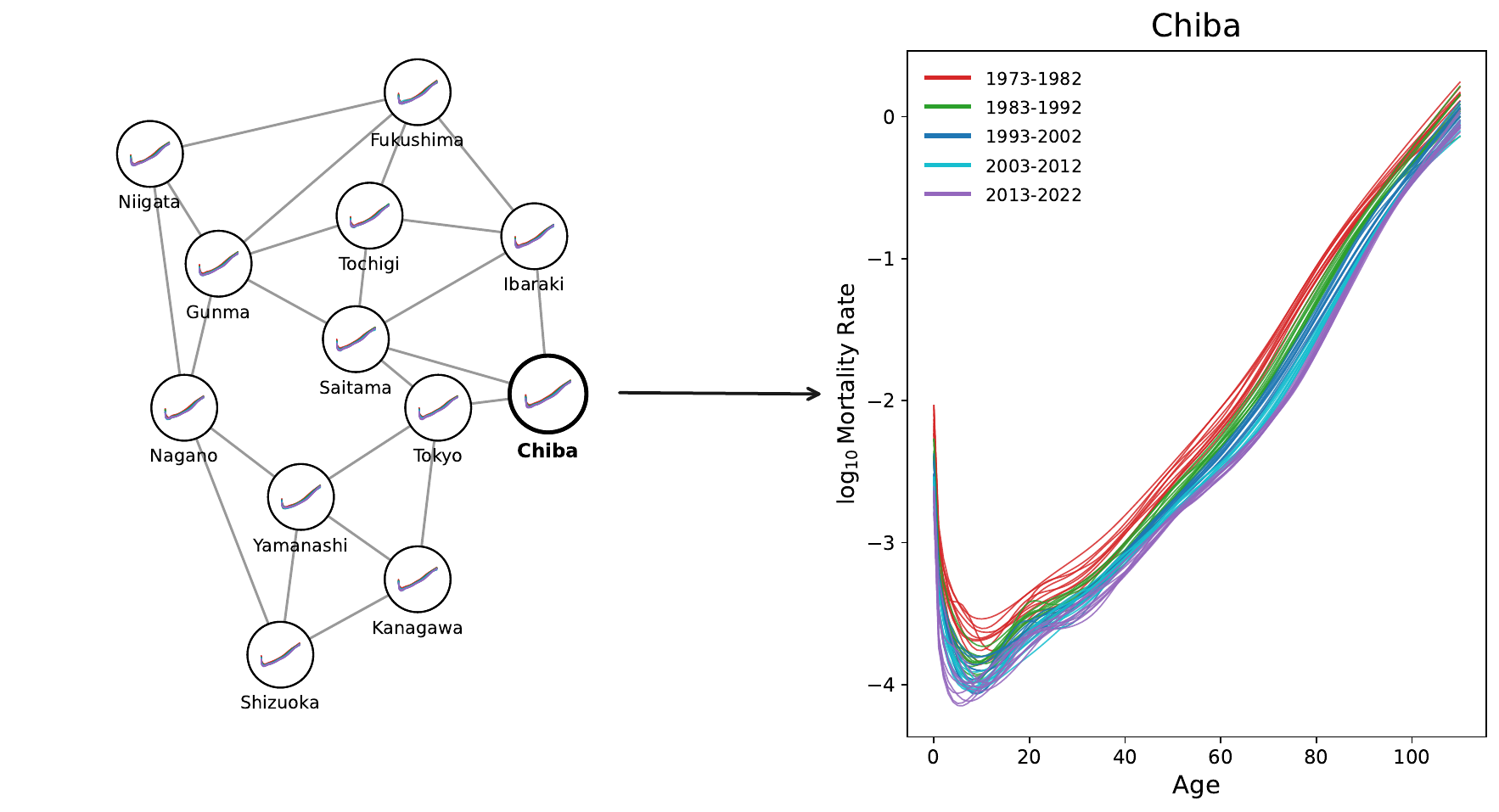}
\caption{\small Illustration of network-linked functional time series using age-specific log-mortality rates from Japan. The left panel provides a schematic illustration for selected prefectures, with edges indicating geographic adjacency and each node containing age-specific log-mortality curves. The right panel displays smoothed age-specific log-mortality curves for Chiba from 1973 to 2022.}\label{fig:network_linked_fts_intro}
\end{figure}

A functional time series is a sequence of curves observed over time. Such series often arise in collections and may be linked through a network. Figure~\ref{fig:network_linked_fts_intro} illustrates this structure using the $\log_{10}$ of Japanese age-specific mortality rates. The left panel shows a subnetwork formed by several selected regions. In this graph, each region is represented as a node carrying a sequence of annual age-specific log-mortality curves. A mortality curve is naturally viewed as a function of age, and the temporal ordering of these curves forms a functional time series. When we forecast the future mortality curve of a target region, such as Chiba, information from geographically connected regions may provide additional predictive power. We refer to this problem as network-linked functional time series forecasting. In such problems, curve-valued time series are observed on the nodes of a graph, and the goal is to forecast future curves while accounting for cross-node dependence.
 
Existing forecasting methods for functional time series can model the temporal evolution of curves for a target node, but they often leave cross-node dependence outside the forecasting mechanism. This limitation becomes important in network-linked functional time series, where connected nodes may contain predictive information that is not available from the target node alone. Therefore, we develop a structured forecasting framework that decomposes each forecast into a within-node temporal component and a cross-node graph component. The temporal component models the target node's own functional dynamics through functional regression. In parallel, the graph component uses a graph neural network to extract complementary predictive information from neighboring nodes. These components are integrated to exploit both temporal and network dependence while retaining a direct interpretation of their distinct contributions.

A large body of work addresses forecasting problems for functional time series. Early approaches modeled the temporal evolution of curves through functional autoregressive and moving-average processes \citep[see, e.g.,][]{bosq2000linear, klepsch2017prediction}. A complementary and now widely used strategy is to smooth each curve, represent it by functional principal component scores, and forecast these scores using standard univariate time series models. This approach was introduced by \citet{hyndman2007robust} for age-specific mortality and fertility forecasting, and was later extended by \citet{hyndman2009199} through weighted functional principal component analysis and partial least squares. For stationary functional time series, \citet{aue2015prediction} combined functional principal component analysis with standard multivariate time series models and showed improved forecasting performance over autoregressive approaches.

Beyond modeling individual functional time series, subsequent research has explored how to capture dependence across multiple series. Forecast reconciliation provides a way to account for aggregation constraints among grouped mortality series \citep[see, e.g.,][]{shang2017grouped, SH17}. For high-dimensional functional time series, factor-based methods capture cross-sectional dependence through a small number of latent factors. \citet{gao2019high} combined dynamic functional principal component analysis with factor models. \citet{tavakoli2023factor} directly decomposed functional time series into common and idiosyncratic components. Another line of research addresses nonstationarity through model-free functional singular spectrum analysis \citep{trinka2023functional} or functional factor models \citep{tavakoli2023factor, GQW+26, LLS+26}. For the problem considered in this paper, these methods provide a basis for modeling temporal dependence within a node, but they do not explicitly incorporate a prespecified graph structure to model interactions among connected nodes.

Functional data analysis treats entire curves as statistical objects and adapts methods such as smoothing, linear modeling, and principal component analysis to curve-valued data \citep{ramsay1991some,ramsay1997functional}. Function-on-function regression provides a direct framework for modeling relationships between functional predictors and functional responses \citep{shimokawa2000expansion}. Subsequent developments include methods for sparsely and irregularly observed curves \citep{yao2005functional}, penalized estimation of function-on-function effects \citep{ivanescu2015penalized}, and functional additive mixed models \citep{scheipl2015functional}. A broader review is provided by \citet{morris2015functional}. These developments motivate the temporal component of our model.

Early work incorporated spatial structure into functional regression by allowing relationships to vary across locations. \citet{yamanishi20038} developed a geographically weighted functional multiple regression for this purpose. Subsequent studies broadened the focus from spatially varying regression relationships to dependence among multiple functional variables. \citet{chiou2016multivariate} proposed a multivariate functional linear regression to predict functional responses from multiple functional predictors. Their method uses multivariate functional principal component analysis to capture cross-correlations among component functions. \citet{fontanella2020g} later applied graphical lasso to estimate conditional dependence networks among functional observations.

More recent studies have represented relationships among functional variables through a graph. \citet{romano2025developments} proposed a network-weighted functional regression model that uses graph-based weights to obtain node-specific fits. Their study focused on network-weighted regression and uncertainty quantification. For multivariate functional data, \citet{dey2025graph} developed graph-constrained methods with a prespecified inter-variable graph. These studies indicate that spatial or graph structure has begun to receive attention in functional dependence modeling. However, their main focus differs from the forecasting problem considered here, which requires explicitly incorporating information from connected nodes when forecasting future curves. Graph convolutional networks (GCNs) offer such a mechanism.

Spectral graph theory provided a foundation for early graph convolution methods. \citet{defferrard2016convolutional} constructed efficient graph convolutions using localized Chebyshev polynomial filters, and \citet{kipf2016semi} derived a first-order approximation that became a widely used GCN formulation. Subsequent work extended graph-based aggregation in several directions. \citet{velivckovic2018graph} refined the aggregation step by assigning learned attention weights to connected nodes. For graph-structured signals that evolve over time, graph convolution has been combined with temporal models in applications such as traffic forecasting \citep{yu2017spatio,li2018diffusion}. For surveys of graph neural networks, see \citet{zhang2019graph} and \citet{wu2020comprehensive}. On the theoretical side, \citet{lv2021generalization} derived Rademacher-complexity-based generalization bounds for GCNs. These developments show that GCNs provide an effective tool for incorporating information from connected nodes. In the setting considered here, each node carries a curve-valued time series, so graph-based aggregation must be integrated with a functional representation of both predictors and responses.

Existing methods address different aspects of functional time series forecasting, but a more comprehensive framework that explicitly incorporates network structure remains limited. Functional forecasting methods do not explicitly use a prespecified graph to incorporate predictive information from connected nodes. Meanwhile, standard GCNs typically operate on scalar- or vector-valued node features and require adaptation to accommodate functional predictors and responses. These gaps motivate a forecasting framework that integrates temporal modeling with graph-based information aggregation for network-linked functional time series.

Building on this motivation, we propose a unified framework to predict future curves for a target node.
Our main contributions are threefold. First, the model integrates functional regression for the within-node temporal component with a GCN for the cross-node graph component. This formulation incorporates cross-node dependence while retaining the curve-valued nature of the forecasting target. Second, we introduce a regularization term that encourages the two components to carry distinct information, making their respective contributions to the forecast easier to interpret. Third, we derive a finite-sample estimation error bound for the proposed estimator. Under suitable assumptions, this bound decreases as the number of forecast time points increases. In simulations, we examine numerical convergence and compare the model's finite-sample forecasting performance with that of several benchmark methods. An application to Japanese prefecture-level mortality data evaluates empirical forecasting performance and illustrates the model’s temporal and graph components.

The remainder of the paper is organized as follows. We first present the proposed forecasting framework in Section~\ref{sec:methodology}. The theoretical properties of the estimator are then examined in Section~\ref{sec:theoretical}. Simulation studies in Section~\ref{sec:simulation} evaluate the finite-sample forecasting performance, followed by an application to Japanese prefecture-level age-specific mortality data in Section~\ref{sec:application}. Section~\ref{sec:conclusion} concludes the paper by summarizing the main findings and outlining several future research directions.

\section{Methodology}\label{sec:methodology}

Consider a graph $\mathscr{G}=(V,E)$ with node set $V=\{1,\ldots,N\}$ and edge set $E$. Functional observations are recorded at each node at times $t = 1, \dots, T$. At node $i$, let $Y_{i,t}(\cdot)$ denote a real-valued response curve defined on a common compact domain $\mathcal{U}$. The collection $\{Y_{i,t}(\cdot)\}_{i,t}$ forms a high-dimensional functional time series. Cross-node relationships are represented by a fixed undirected graph with a nonnegative adjacency matrix $\boldsymbol{A}=(A_{ij})\in\mathbb{R}^{N\times N}$, where $A_{ij}$ is the weight of the edge between nodes~$i$ and~$j$. For an undirected graph, $\boldsymbol{A}$ is symmetric. For a fixed lag $l\geq1$, let $X_{i,t-l}(\cdot)$
denote the functional predictor used to forecast $Y_{i,t}(\cdot)$. When the functional predictor is taken from the response history at node $i$, we have $X_{i,t-l}=Y_{i,t-l}$, but we use $X$ and $Y$ to denote the predictor and response, respectively. The available forecast time points are therefore indexed by $t = l+1,\dots,T$, yielding $n_{\mathrm{eff}} := T - l$ time points for each node.

To forecast the response curve at each target node $i$, we introduce the following graph-temporal functional additive model (GTFAM):
\begin{equation}
Y_{i,t}(u) \;=\; \underbrace{\alpha(u) + \int_{\mathcal{U}} X_{i,t-l}(s)\,
\beta(s,u)\,ds}_{F_{i,t}(u):\ \text{temporal component}}
\;+\; \underbrace{f_{\text{GCN}}\bigl(\{X_{j,t-l} : j \neq i\},\, \boldsymbol{A} \bigr)(u)}_{G_{i,t}(u):\ \text{graph component}}
\;+\; \varepsilon_{i,t}(u), \quad u \in \mathcal{U},
\label{eq:model}   
\end{equation}
where $\varepsilon_{i,t}(u)$ is a mean-zero random error function. The temporal component $F_{i,t}$ is modeled using function-on-function linear regression to describe how the target node's lagged functional predictor contributes to its future curve. Within this component, the intercept function $\alpha(u)$ captures the baseline level of the response, while the coefficient surface $\beta(s,u)$ links the predictor value at argument $s$ to the response at argument $u$. To incorporate cross-node information, the mapping $f_{\mathrm{GCN}}$ takes the collection of the lagged functional predictors $\{X_{j,t-l}:j\neq i\}$ and the adjacency matrix $\boldsymbol A$ as inputs. It then transforms and aggregates information from connected nodes to produce the graph component $G_{i,t}$.

The additive structure in~\eqref{eq:model} is useful for both forecasting and interpretation. Compared with a temporal-only model, GTFAM allows the forecast to incorporate information from connected nodes through the graph. Relative to a graph-only model, it keeps the target node’s own functional predictor explicitly separated from cross-node aggregation. Thus, $F_{i,t}$ can be interpreted as the within-node temporal component, while $G_{i,t}$ represents the cross-node contribution induced by the network structure. To estimate the model from observed data, the two components in \eqref{eq:model} need to be represented in finite-dimensional forms. Section~\ref{sec:basis} develops these representations, Section~\ref{sec:estimation} presents the estimation procedure, and Section~\ref{sec:convergence} discusses the tuning procedure.

\subsection{Model representation}\label{sec:basis}

The temporal component is represented using B-spline basis vectors $\boldsymbol{\phi}(s)\in\mathbb{R}^{K_x\times1}$ and
$\boldsymbol{\psi}(u)\in\mathbb{R}^{K_y\times1}$ for the predictor and response domains, respectively.
We use the expansions
$X_{i,t-l}(s)\approx\boldsymbol{c}_{i,t-l}^{\top}\boldsymbol{\phi}(s)$,
$\alpha(u)\approx\boldsymbol{\mu}^{\top}\boldsymbol{\psi}(u)$ and
$\beta(s,u)\approx\boldsymbol{\phi}(s)^{\top}\boldsymbol{B}\boldsymbol{\psi}(u)$,
where $\boldsymbol{c}_{i,t-l}\in\mathbb{R}^{K_x\times1}$,
$\boldsymbol{\mu}\in\mathbb{R}^{K_y\times1}$ and $\boldsymbol{B}\in\mathbb{R}^{K_x\times K_y}$.
Substituting these expansions into $F_{i,t}$ defined in (\ref{eq:model}) gives
\begin{equation}
F_{i,t}(u)\approx
\left(\boldsymbol{\mu}
+\boldsymbol{B}^{\top}\boldsymbol{M}\boldsymbol{c}_{i,t-l}\right)^{\top}
\boldsymbol{\psi}(u),
\label{eq:final_fa}
\end{equation}
where
$\boldsymbol{M}=\int_{\mathcal U} \boldsymbol{\phi}(s)\boldsymbol{\phi}(s)^{\top}\,ds \in\mathbb{R}^{K_x\times K_x}$
is the Gram matrix of the predictor basis. A detailed derivation of~\eqref{eq:final_fa} is provided in the Supplementary Material.

A key feature of GTFAM is the graph component $G_{i,t}$, which incorporates cross-node functional information through the graph convolutional network architecture of~\citet{kipf2016semi}. As illustrated in Figure~\ref{fig:network_linked_fts_intro}, each node carries an entire curve, while the edges determine how information is shared across nodes. At the model level, $G_{i,t}$ is a function on $\mathcal{U}$. All input curves are observed on the common observation grid $u_1,\ldots,u_p$, so each feature coordinate has the same functional interpretation across nodes.
We therefore use the grid evaluations directly as node features, avoiding an additional basis projection and the associated truncation error. For each node $j$, define the grid-based representation
\begin{equation*}
\boldsymbol{x}_{j,t-l}
:=\bigl[X_{j,t-l}(u_1),\ldots,X_{j,t-l}(u_p)\bigr]\in\mathbb{R}^{1\times p}. 
\end{equation*}
For a fixed target node $i$, let
$\boldsymbol{H}_{t-l}^{(0,i)} \in \mathbb{R}^{N \times p}$ denote the initial node-feature matrix at time $t-l$, with
\begin{equation*}
\bigl[\boldsymbol{H}_{t-l}^{(0,i)}\bigr]_{j,:}
:=
\begin{cases}
\boldsymbol{x}_{j,t-l}, & j \neq i,\\
\boldsymbol{0}_{1\times p}, & j = i.
\end{cases}
\end{equation*}
The target node’s row is set to zero so that its own lagged functional predictor contributes only through the temporal component, whereas the graph component is constructed from cross-node functional information.

Let $\boldsymbol{\widetilde{A}}=\boldsymbol{A}+\boldsymbol{I}_N$ denote the adjacency matrix with self-loops, and let $\boldsymbol{\widetilde{D}}$ be the corresponding degree matrix with diagonal entries $\widetilde{D}_{ii}=\sum_{j=1}^N\widetilde{A}_{ij}$. The normalized graph convolution filter is then given by
\(
\boldsymbol{\bar{A}}
=
\boldsymbol{\widetilde{D}}^{-1/2}\boldsymbol{\widetilde{A}}\boldsymbol{\widetilde{D}}^{-1/2}.
\)
Because $\boldsymbol{A}$ has nonnegative entries and self-loops are added,
$\widetilde{D}_{ii}>0$ for every node $i$, which ensures that
$\boldsymbol{\widetilde{D}}^{-1/2}$ is well defined.
A graph convolutional layer updates the node representations by
\begin{equation*}
\boldsymbol{H}^{(r)}
=
\sigma\!\left(
\boldsymbol{\bar{A}}\boldsymbol{H}^{(r-1)} \boldsymbol{W}_G^{(r)}
\right), \quad r=1,\ldots,R,
\end{equation*}
where $\boldsymbol{H}^{(r)}$ is the node representation at layer $r$, $\boldsymbol{W}_G^{(r)}$ is a trainable weight matrix, and $\sigma(\cdot)$ is an elementwise activation function. Each layer $r$ uses the graph convolution filter $\boldsymbol{\bar{A}}$ to aggregate information across connected nodes and $\boldsymbol{W}_G^{(r)}$ to transform node features, so stacking these layers allows information to propagate over multi-hop neighborhoods. In our regression setting, we use a two-layer GCN with a ReLU hidden layer and a linear output layer, given by
\begin{equation}
f_{\mathrm{GCN}}\left(\boldsymbol{H}_{t-l}^{(0,i)}, \boldsymbol{A}\right)
=
\boldsymbol{\bar{A}}\,
\sigma\!\left(
\boldsymbol{\bar{A}}\boldsymbol{H}_{t-l}^{(0,i)} \boldsymbol{W}_G^{(1)}
\right)
\boldsymbol{W}_G^{(2)}
\in \mathbb{R}^{N \times p},
\label{eq:gcn}
\end{equation}
where $\boldsymbol{W}_G^{(1)}\in\mathbb{R}^{p\times d_h}$ and
$\boldsymbol{W}_G^{(2)}\in\mathbb{R}^{d_h\times p}$ are trainable weight matrices, $d_h$ is the hidden dimension, and $\sigma(\cdot)$ is the ReLU activation. For target node $i$, the $i$\textsuperscript{th} row of the GCN
output gives the grid values of the graph component $G_{i,t}$, i.e.
\begin{equation*}
\bigl[f_{\mathrm{GCN}}(\boldsymbol{H}_{t-l}^{(0,i)}, \boldsymbol{A})\bigr]_{i,:}
=
\bigl(
G_{i,t}(u_1),\ldots,G_{i,t}(u_p)
\bigr)
\in\mathbb{R}^{1\times p}.
\end{equation*}

\begin{figure}[!htb]
\centering
\begin{tikzpicture}
[
    node distance=0.5cm and 0.7cm,
    data/.style={rectangle, draw, rounded corners, fill=blue!10,
                 minimum width=2.0cm, minimum height=0.75cm, align=center, font=\footnotesize},
    op/.style={rectangle, draw, rounded corners, fill=orange!20,
               minimum width=2.0cm, minimum height=0.75cm, align=center, font=\footnotesize},
    output/.style={rectangle, draw, rounded corners, fill=green!20,
                   minimum width=2.0cm, minimum height=0.75cm, align=center, font=\footnotesize},
    filter/.style={rectangle, draw, rounded corners, fill=blue!20,
                   minimum width=3.8cm, minimum height=0.75cm, align=center, font=\footnotesize},
    sum/.style={circle, draw, thick, minimum size=0.6cm, inner sep=0pt, font=\footnotesize},
    arrow/.style={-Stealth, thick},
    dasharrow/.style={-Stealth, thick, dashed, gray}
]
\node[data] (Xi) {$X_{i,t-l}(\cdot)$\\(target-node\\lagged predictor)};
\node[op, right=1.0cm of Xi] (Proj) {Basis\\representation};
\node[op, right=1.0cm of Proj] (LinMap) {Temporal\\coefficient map};
\node[output, right=1.0cm of LinMap] (F) {${F}_{i,t}$\\(temporal)};

\node[data, below=2.2cm of Xi] (Xj) {$\{X_{j,t-l}(\cdot)\}_{j\neq i}$\\(other-node\\lagged predictors)};
\node[op, right=1.1cm of Xj] (GCN1) {GCN layer 1\\(ReLU)};
\node[op, right=1.1cm of GCN1] (GCN2) {GCN layer 2\\(linear)};
\node[output, right=1.1cm of GCN2] (G) {${G}_{i,t}$\\(graph)};

\node[filter] at ($(Proj.north)!0.5!(LinMap.north) + (0,1.0cm)$) (Basis)
   {B-spline bases $\{\phi_k\},\, \{\psi_m\}$};

\node[filter] at ($(GCN1.south)!0.5!(GCN2.south) + (0,-1.0cm)$) (Adj)
   {Graph filter $\boldsymbol{\bar{A}} =\boldsymbol{\widetilde{D}}^{-1/2}\boldsymbol{\widetilde{A}}\boldsymbol{\widetilde{D}}^{-1/2}$};

\node[sum, right=2.0cm of F, yshift=-1.7cm] (plus) {$+$};
\node[output, right=of plus] (Yhat) {$\widehat{Y}_{i,t}$};

\draw[arrow] (Xi) -- (Proj);
\draw[arrow] (Proj) -- node[above, font=\scriptsize] {$\boldsymbol{c}_{i,t-l}$} (LinMap);
\draw[arrow] (LinMap) -- (F);

\draw[arrow] (Xj) -- node[above, font=\scriptsize] {$\boldsymbol{H}_{t-l}^{(0,i)}$} (GCN1);
\draw[arrow] (GCN1) -- node[above, font=\scriptsize] {$\boldsymbol{H}^{(1)}$} (GCN2);
\draw[arrow] (GCN2) -- (G);

\draw[dasharrow] (Basis.south -| Proj) -- (Proj.north);
\draw[dasharrow] (Basis.south -| LinMap) -- (LinMap.north);

\draw[dasharrow] (Adj.north -| GCN1) -- (GCN1.south);
\draw[dasharrow] (Adj.north -| GCN2) -- (GCN2.south);

\draw[arrow] (F.east) -| (plus);
\draw[arrow] (G.east) -| (plus);
\draw[arrow] (plus) -- (Yhat);

\draw[dashed, gray] (F.south) -- (G.north);
\node[gray, font=\scriptsize] at ($(F)!0.5!(G) + (0.7cm, 0)$) {orthogonality penalty};
\end{tikzpicture}
\caption{\small Architecture of the proposed forecasting model GTFAM. Top: $X_{i,t-l}(\cdot)$ is represented using B-spline bases and mapped to ${F}_{i,t}$. Bottom: $\{X_{j,t-l}(\cdot)\}_{j\neq i}$ is propagated through a two-layer GCN with graph convolution filter $\boldsymbol{\bar{A}}$ to give ${G}_{i,t}$. The dashed link denotes the orthogonality penalty.}
\label{fig:framework}
\end{figure}
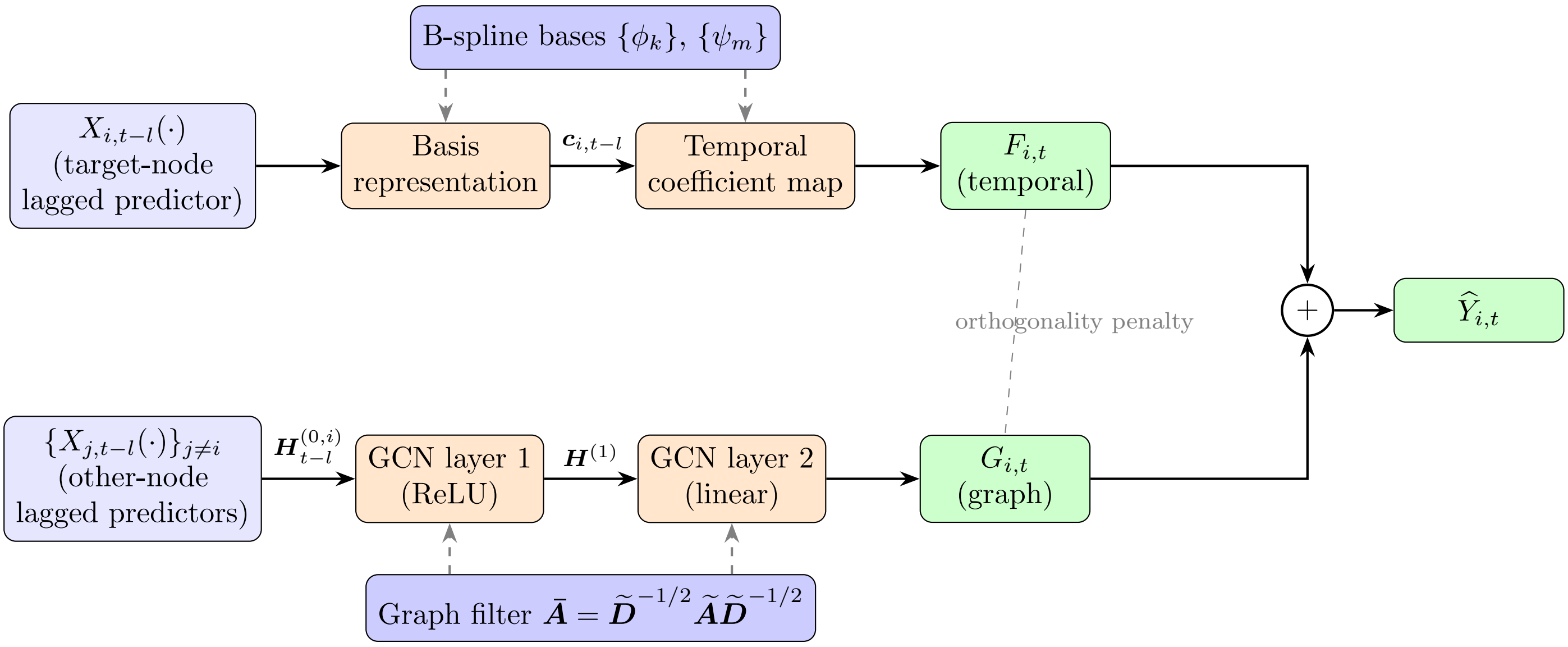

The two pathways in Figure~\ref{fig:framework} provide representations of the temporal and graph components on the same functional domain. Since the graph component is obtained on the common observation grid $u_1,\ldots,u_p$, we evaluate the temporal component in \eqref{eq:final_fa} on the same grid. The two components are then combined pointwise to form the systematic component 
\(
{F}_{i,t}(u) + {G}_{i,t}(u)
\)
of the forecast.
The dashed link in Figure~\ref{fig:framework} indicates the orthogonality penalty between the two components, which is introduced formally in Section~\ref{sec:estimation}.

\subsection{Parameter estimation}\label{sec:estimation}

For a fixed target node $i$, the representations in Section~\ref{sec:basis} allow us to fit GTFAM by jointly estimating a finite set of parameters. The B-spline basis functions, the predictor coefficients $\boldsymbol{c}_{i,t-l}$, the Gram matrix $\boldsymbol{M}$, and the graph convolution filter $\boldsymbol{\bar{A}}$ are treated as fixed once constructed from the observed data. The trainable parameters are collected in $\boldsymbol{\theta}_F = \{\boldsymbol{\mu}, \boldsymbol{B}\}$ and $\boldsymbol{\theta}_G = \{\boldsymbol{W}_G^{(1)}, \boldsymbol{W}_G^{(2)}\}$ for the temporal and graph components, respectively. To make this dependence explicit, we write the two parameterized components as $F_{i,t} = f_{\boldsymbol{\theta}_F}(X_{i,t-l})$ and $G_{i,t} = g_{\boldsymbol{\theta}_G}(\boldsymbol{X}_{-i,t-l}; \boldsymbol{A})$, where $\boldsymbol{X}_{-i,t-l} := \{X_{j,t-l} : j \neq i\}$ denotes the collection of \(l\)-lagged functional predictors from the remaining nodes.

The parameters $\boldsymbol{\theta}_F$ and $\boldsymbol{\theta}_G$ are estimated jointly by minimizing the discrepancy between the observed response curve and the sum of the two model components. We first define the data-fitting loss as
\begin{equation*}
\mathcal{L}_{\mathrm{data}}(\boldsymbol{\theta}_F,\boldsymbol{\theta}_G)
= \frac{1}{n_{\mathrm{eff}}} \sum_{t=l+1}^{T} \left\|Y_{i,t}(\cdot) -
f_{\boldsymbol{\theta}_F}(X_{i,t-l}) - g_{\boldsymbol{\theta}_G}(\boldsymbol{X}_{-i,t-l};\boldsymbol{A}) \right\|_{L_2(\mathcal{U})}^{2}.
\end{equation*}

For a square-integrable function $h$ on $\mathcal{U}$, the squared $L_2(\mathcal{U})$ norm is defined as
\(
\|h\|_{L_2(\mathcal{U})}^{2}
=
\int_{\mathcal{U}} h(u)^2\,du.
\)
When $h$ is sufficiently smooth, the integral can be approximated numerically by
\(
\int_{\mathcal{U}} h(u)\,du
\approx
\sum_{a=1}^{p}\omega_a h(u_a),
\)
where $\omega_a$ are quadrature weights obtained using the trapezoidal rule on the observation grid. Accordingly, the grid-based approximation to the data-fitting loss is
\begin{equation*}
\begin{aligned}
\mathcal{L}_{\mathrm{data}}^{\mathrm{grid}}
(\boldsymbol{\theta}_F,\boldsymbol{\theta}_G)
=
\frac{1}{n_{\mathrm{eff}}}
\sum_{t=l+1}^{T}
\sum_{a=1}^{p}
\omega_a
\Big[
Y_{i,t}(u_a)
-
f_{\boldsymbol{\theta}_F}(X_{i,t-l})(u_a) 
-
g_{\boldsymbol{\theta}_G}(\boldsymbol{X}_{-i,t-l};\boldsymbol{A})(u_a)
\Big]^2.
\end{aligned}
\end{equation*}

In addition to the data-fitting loss, separate regularization terms are imposed on the temporal and graph parameters. Specifically, define
\begin{equation*}
\|\boldsymbol{\theta}_F\|_2^2
=
\|\boldsymbol{\mu}\|_2^2
+
\|\boldsymbol{B}\|_F^2,
\qquad
\|\boldsymbol{\theta}_G\|_2^2
=
\|\boldsymbol{W}_G^{(1)}\|_F^2
+
\|\boldsymbol{W}_G^{(2)}\|_F^2,
\end{equation*}
where $\|\cdot\|_F$ denotes the Frobenius norm. Beyond parameter regularization, the additive decomposition may still exhibit substantial overlap between the temporal and graph contributions, which can weaken its interpretation. To encourage a clearer separation, we add a soft orthogonality penalty
\begin{equation*}
\mathcal{P}_{\mathrm{orth}}(\boldsymbol{\theta}_F,\boldsymbol{\theta}_G)
=
\frac{1}{n_{\mathrm{eff}}}\sum_{t=l+1}^{T}
\left(
\frac{\langle {F}_{i,t},{G}_{i,t}\rangle}
{\|{F}_{i,t}\|\,\|{G}_{i,t}\|+\eta}
\right)^2,
\end{equation*}
where $\langle\cdot,\cdot\rangle$ and $\|\cdot\|$ denote the Euclidean inner product and norm, respectively, and $\eta > 0$ is a small constant for numerical stability. The squared-cosine form depends on the angle between the two components. Other orthogonality penalties or hard orthogonalization procedures, such as Gram--Schmidt-type corrections, can be used in the same fashion.

Combining the data-fitting loss and regularization terms gives the joint objective
\begin{equation}
\begin{aligned}
\mathcal{L}(\boldsymbol{\theta}_F,\boldsymbol{\theta}_G)
=
\mathcal{L}_{\mathrm{data}}^{\mathrm{grid}}
(\boldsymbol{\theta}_F,\boldsymbol{\theta}_G)
+ 
\lambda_F \|\boldsymbol{\theta}_F\|_2^2 + \lambda_G \|\boldsymbol{\theta}_G\|_2^2
+
\lambda_{\mathrm{orth}}
\mathcal{P}_{\mathrm{orth}}(\boldsymbol{\theta}_F,\boldsymbol{\theta}_G).
\end{aligned}
\label{eq:total_loss}
\end{equation}
Here, $\lambda_F,\lambda_G,\lambda_{\mathrm{orth}}\geq 0$ control the strengths of the temporal, graph, and orthogonality penalties, respectively. Joint minimization gives the parameter estimates
\begin{equation*}
(\widehat{\boldsymbol{\theta}}_F,\widehat{\boldsymbol{\theta}}_G)
=
\underset{\boldsymbol{\theta}_F,\boldsymbol{\theta}_G}{\arg\min}
\;
\mathcal{L}(\boldsymbol{\theta}_F,\boldsymbol{\theta}_G).
\end{equation*}
The fitted temporal and graph components are then given by
\(
\widehat{F}_{i,t}
=
f_{\widehat{\boldsymbol{\theta}}_F}(X_{i,t-l})
\)
and
\(
\widehat{G}_{i,t}
=
g_{\widehat{\boldsymbol{\theta}}_G}
(\boldsymbol{X}_{-i,t-l};\boldsymbol{A}).
\)
Their sum gives the fitted response
\(
\widehat{Y}_{i,t}
=
\widehat{F}_{i,t}
+
\widehat{G}_{i,t}.
\)

\subsection{Tuning procedure}\label{sec:convergence}

After fixing the lag $l$, we have $n_{\mathrm{eff}}$ forecast time points. We partition these time points chronologically into training, validation, and test sets for all forecasting experiments.  This split preserves the temporal ordering of the functional time series and avoids using future observations. Model parameters are estimated using the training set, and hyperparameters are selected based on validation performance. The test set is held out throughout the tuning procedure and is used only for the final assessment of forecasting accuracy. The main tuning parameters include the GCN hidden dimension, the learning rate, and the regularization parameters $\lambda_F$, $\lambda_G$, and $\lambda_{\mathrm{orth}}$. The numbers of B-spline basis functions are fixed at $K_x=K_y=16$, with cubic B-splines used for both functional predictors and responses. The maximum number of training epochs is treated as a computational budget and may be adjusted according to the size and complexity of the data.

Table~\ref{tab:hyperparameters} lists the candidate values used in the grid search. The grid is designed to cover both model capacity and optimization stability: the hidden dimension controls the size of the GCN representation, while the learning rate governs the behavior of gradient-based training. Since an inappropriate learning rate can lead to unstable GCN optimization, we include it as a tuning parameter, consistent with the discussion in \citet{zhao2025ensuring}. The regularization parameters $\lambda_F$ and $\lambda_G$ control the complexity of the temporal and graph components, respectively, while $\lambda_{\mathrm{orth}}$ controls the strength of the orthogonality penalty. We select the hyperparameter configuration with the lowest forecasting loss on the validation set.

\begin{table}[!htb]
\centering
\tabcolsep 0.6in
\caption{Hyperparameter settings and tuning ranges}\label{tab:hyperparameters}
\begin{tabular}{@{}ll@{}}
\toprule
Hyperparameter & Candidate values \\
\midrule
GCN hidden dimension
& $\{8,16,32,64\}$ \\
Learning rate
& $\{10^{-3},5\times10^{-3},10^{-2},10^{-1}\}$ \\
$\lambda_F$
& $\{10^{-3},10^{-2},5\times10^{-2},10^{-1},5\times10^{-1}\}$ \\
$\lambda_G$
& $\{10^{-3},10^{-2},5\times10^{-2},10^{-1},5\times10^{-1}\}$ \\
$\lambda_{\mathrm{orth}}$
& $\{10^{-2},5\times10^{-2},10^{-1},5\times10^{-1}\}$ \\
\bottomrule
\end{tabular}
\end{table}

Given the finite-dimensional estimation framework described in Section~\ref{sec:estimation}, we next consider the numerical convergence of the joint estimation procedure for $\boldsymbol{\theta}_F$ and $\boldsymbol{\theta}_G$. Gradients with respect to all trainable parameters are computed using PyTorch's automatic differentiation. Because the graph component involves a nonlinear ReLU activation and multiple weight matrices, the joint objective~\eqref{eq:total_loss} is nonconvex. Numerical convergence is therefore examined through the evolution of the penalized training objective and its gradients across epochs. Specifically, let $\boldsymbol{\theta}_F^{(k)}$ and $\boldsymbol{\theta}_G^{(k)}$ denote the parameter values
used to evaluate the objective at epoch $k$, and define $\mathcal{L}^{(k)}
= \mathcal{L}\bigl(\boldsymbol{\theta}_F^{(k)},\boldsymbol{\theta}_G^{(k)}\bigr).$ At each epoch $k$, we record $\mathcal{L}^{(k)}$ together with the overall gradient norm 
\(
g^{(k)}
=
\left\|
\nabla_{\boldsymbol{\theta}_F,\boldsymbol{\theta}_G}
\mathcal{L}^{(k)}
\right\|_2.
\)
To further quantify the stabilization of the objective across successive epochs, we define its relative change as 
\(
\Delta_{\mathcal{L}}^{(k)}
=
\frac{
\left|\mathcal{L}^{(k)}-\mathcal{L}^{(k-1)}\right|
}{
1+\left|\mathcal{L}^{(k-1)}\right|
}.
\)
The objective value, its relative change, and the gradient norm provide complementary measures of numerical stabilization during training. Since the model contains separate temporal and graph parameter blocks, we additionally monitor
\(
g_F^{(k)}
=
\left\|
\nabla_{\boldsymbol{\theta}_F}
\mathcal{L}^{(k)}
\right\|_2
\)
and
\(
g_G^{(k)}
=
\left\|
\nabla_{\boldsymbol{\theta}_G}
\mathcal{L}^{(k)}
\right\|_2
\)
to assess the convergence behavior of the two blocks separately. The Supplementary Material reports these diagnostics for the simulation study in Section~\ref{sec:simulation}.


\section{Theoretical Properties}\label{sec:theoretical}

We study the theoretical properties of the proposed estimator for model \eqref{eq:model}. We first examine the effect of the orthogonality penalty. Proposition~\ref{prop:orth_penalty_vanishes} shows that the soft orthogonality penalty at the fitted solution tends to zero as its tuning parameter approaches infinity. We then establish a finite-sample estimation error bound in Theorem~\ref{thm:estimation_error}. This bound is derived by separately controlling the Rademacher complexities of the function-on-function regression class and the graph convolutional network class, as established in Lemmas~\ref{lem:flr_rademacher_complexity} and \ref{lem:gcn_rademacher_bound}, respectively. Under suitable assumptions, the estimation error is \(O_p(n_{\mathrm{eff}}^{-1/2})\).

\subsection{Theoretical setup}

For the theoretical analysis, we take $\mathcal{U}=[0,1]$ and fix an arbitrary target node $i$. For simplicity, we suppress the node index in this section. For $t=l+1,\dots,T$, let $Y_t$ denote the response curve and $X_{t-l}$ the functional predictor at the target node. Thus, there are $n_{\mathrm{eff}}=T-l$ time points for this target node. We use $\boldsymbol{X}_{-i,t-l}= \{X_{j,t-l} : j \neq i\}$ to denote the collection of functional predictors from the remaining nodes. Define 
\(
\boldsymbol{Z}_t=\bigl(Y_t,X_{t-l},\boldsymbol X_{-i,t-l}\bigr).
\)
The adjacency matrix \(\boldsymbol{A}\) is treated as fixed and is excluded from \(\boldsymbol{Z}_t\). Let \(\Theta_F\) and \(\Theta_G\) be the parameter spaces for the temporal component and the graph component, respectively. The corresponding function classes are
\(\mathcal F=\{f_{\boldsymbol{\theta}_F}:\boldsymbol{\theta}_F\in\Theta_F\}\) and
\(\mathcal G=\{g_{\boldsymbol{\theta}_G}:\boldsymbol{\theta}_G\in\Theta_G\}\). For each parameter pair
\((\boldsymbol{\theta}_F,\boldsymbol{\theta}_G)\in\Theta_F\times\Theta_G\), the additive predictor is
\(h_{\boldsymbol{\theta}_F,\boldsymbol{\theta}_G}
=
f_{\boldsymbol{\theta}_F}(X_{t-l})
+
g_{\boldsymbol{\theta}_G}(\boldsymbol X_{-i,t-l};\boldsymbol{A})\),
and the corresponding predictor class is
\(\mathcal H^{\mathrm{pred}}
=
\{h_{\boldsymbol{\theta}_F,\boldsymbol{\theta}_G}:(\boldsymbol{\theta}_F,\boldsymbol{\theta}_G)\in\Theta_F\times\Theta_G\}\).
Then
\(\mathcal H^{\mathrm{pred}}=\mathcal F+\mathcal G\), where
\(\mathcal F+\mathcal G=\{f+g:f\in\mathcal F,\ g\in\mathcal G\}\).
The unpenalized loss function is defined as
\(
\ell_{\boldsymbol{\theta}_F,\boldsymbol{\theta}_G}(\boldsymbol{Z}_t)
=
\left\|
Y_t
-
f_{\boldsymbol{\theta}_F}(X_{t-l})
-
g_{\boldsymbol{\theta}_G}(\boldsymbol X_{-i,t-l};\boldsymbol{A})
\right\|_{L_2(\mathcal U)}^2,
\)
and the corresponding loss function class is
\(\mathcal H^{\mathrm{loss}}
=
\{\ell_{\boldsymbol{\theta}_F,\boldsymbol{\theta}_G}:(\boldsymbol{\theta}_F,\boldsymbol{\theta}_G)\in\Theta_F\times\Theta_G\}\).

We now formally introduce the Rademacher complexity tools used throughout the proofs. Rademacher complexity measures the ability of a function class to fit random noise generated by independent Rademacher variables~\citep{ledoux1991probability, bartlett2002rademacher}. A larger Rademacher complexity indicates a richer function class and usually leads to a looser estimation error bound, while a smaller one implies better control of the generalization gap. 
\begin{definition}
\label{def:abs_rade_com}
Let \(\mathcal K\) be a class of real-valued functions defined on the sequence 
\(\boldsymbol{Z}_t\). 
We define the absolute empirical Rademacher complexity by
\begin{equation*}
\widehat{\mathfrak R}^{\,\mathrm{abs}}_{n_{\mathrm{eff}}}(\mathcal K)
=
\mathbb E_{\xi}
\left[
\sup_{k\in\mathcal K}
\left|
\frac{2}{n_{\mathrm{eff}}}
\sum_{t=l+1}^{T}
\xi_t k(\boldsymbol{Z}_t)
\right|
\right],
\end{equation*}
where \(\xi_{l+1},\ldots,\xi_T\) are independent Rademacher random variables, independent of the data. For function-valued classes, we use the analogous version with the absolute value replaced by the \({L_2(\mathcal{U})}\) norm, namely
\begin{equation*}
\widehat{\mathfrak R}^{\,\mathrm{abs}}_{n_{\mathrm{eff}}}(\mathcal F)
=
\mathbb E_{\xi}
\left[
\sup_{f_{\boldsymbol{\theta}_F}\in\mathcal F}
\left\|
\frac{2}{n_{\mathrm{eff}}}
\sum_{t=l+1}^{T}
\xi_t f_{\boldsymbol{\theta}_F}(X_{t-l})
\right\|_{L_2(\mathcal{U})}
\right].
\end{equation*}
\end{definition}

\subsection{Main results}

Proposition~\ref{prop:orth_penalty_vanishes} shows that the proposed soft orthogonality penalty becomes increasingly restrictive as \(\lambda_{\mathrm{orth}}\) grows. Therefore, this regularization term provides a theoretical justification for separating the within-node temporal contribution from the cross-node graph contribution.

\begin{proposition}
\label{prop:orth_penalty_vanishes}
With $\lambda_F$ and $\lambda_G$ fixed, let
\( \left(
\widehat{\boldsymbol{\theta}}_{F}(\lambda_{\mathrm{orth}}),\widehat{\boldsymbol{\theta}}_{G}(\lambda_{\mathrm{orth}}) \right) 
=
\arg\min_{\boldsymbol{\theta}_F,\boldsymbol{\theta}_G}\mathcal{L}(\boldsymbol{\theta}_F,\boldsymbol{\theta}_G;\lambda_{\mathrm{orth}}).
\)
We have
\begin{equation*}
\mathcal{P}_{\mathrm{orth}}
\left(
\widehat{\boldsymbol{\theta}}_{F}(\lambda_{\mathrm{orth}}),\widehat{\boldsymbol{\theta}}_{G}(\lambda_{\mathrm{orth}}) \right) 
\to 0
\quad
\text{as  }
\lambda_{\mathrm{orth}}\to\infty.
\end{equation*}
\end{proposition}
As $\lambda_{\mathrm{orth}} \to \infty$, the normalized empirical alignment between the two fitted components is driven toward zero, so the additive decomposition becomes asymptotically orthogonal. 
In practice, a finite value of $\lambda_{\mathrm{orth}}$ provides a trade-off between component separation and goodness-of-fit. We select $\lambda_{\mathrm{orth}}$ by grid search, as described in Section~\ref{sec:convergence}.

\medskip

Since the squared loss is not globally Lipschitz, we impose standard boundedness conditions on the response and predictor outputs. Under these conditions, the squared loss is Lipschitz over the bounded predictor class, which enables the subsequent Rademacher complexity analysis. 

\begin{assumption}
\label{ass:overall_bounded}
There exist constants \(B_Y>0\), \(B_F>0\), and \(B_G>0\) such that, uniformly over all forecast time points and all \(\boldsymbol{\theta}_F\in \Theta_F\), \(\boldsymbol{\theta}_G\in \Theta_G\),
\(\|Y_t\|_{L_2(\mathcal U)}\le B_Y\),
\(\|f_{\boldsymbol{\theta}_F}(X_{t-l})\|_{L_2(\mathcal U)}\le B_F\), and
\(\|g_{\boldsymbol{\theta}_G}(\boldsymbol X_{-i,t-l};\boldsymbol{A})\|_{L_2(\mathcal U)}\le B_G\).
Consequently, \(\|h_{\boldsymbol{\theta}_F,\boldsymbol{\theta}_G}\|_{L_2(\mathcal U)}\le B_F+B_G\).
\end{assumption}

\begin{lemma}\label{lem:lipschitz_squared_loss}
Under Assumption~\ref{ass:overall_bounded}, for any two predictors \(h_1,h_2\in\mathcal H^{\mathrm{pred}}\) and any forecast time point \(t\),
\begin{equation*}
\left|
\|Y_t-h_1\|_{L_2(\mathcal U)}^2
-
\|Y_t-h_2\|_{L_2(\mathcal U)}^2
\right|
\le
2L_{\mathrm{lips}}
\|h_1-h_2\|_{L_2(\mathcal U)},
\end{equation*}
where
\(
L_{\mathrm{lips}}=B_Y+B_F+B_G.
\)
Consequently, the squared loss is Lipschitz on the bounded predictor class.
\end{lemma}

We first derive a complexity bound for the function-on-function regression component. In Section~\ref{sec:basis}, the temporal component is represented as $F_{i,t}(u)\approx\left(\boldsymbol{\mu}
+\boldsymbol{B}^{\top}\boldsymbol{M}\boldsymbol{c}_{i,t-l}\right)^{\top} \boldsymbol{\psi}(u).$ For notational simplicity, define the design vector as $\boldsymbol d_{t-l}= \boldsymbol{M}\boldsymbol{c}_{i,t-l}.$ To control the empirical Rademacher complexity of the function-on-function regression class, we impose the following boundedness conditions on \(\boldsymbol d_{t-l}\) and the temporal parameters \(\boldsymbol{\theta}_F=\{\boldsymbol{\mu},\boldsymbol{B}\}\).

\begin{assumption}
\label{ass:flr_bounded}
There exist constants \(C_d>0\) and \(R_F>0\) such that
\(\frac{1}{n_{\mathrm{eff}}}\sum_{t=l+1}^{T}\|\boldsymbol d_{t-l}\|_2^2\le C_d^2\)
and \( \|\boldsymbol{\theta}_F\|_2^2=\|\boldsymbol{\mu}\|_2^2+\|\boldsymbol{B}\|_F^2\le R_F\).
\end{assumption}

Assumption~\ref{ass:flr_bounded} controls two distinct sources of complexity. The bound $C_d$ controls the average magnitude of the empirical design vectors. The parameter bound $R_F$ restricts the flexibility of the temporal component and is consistent with the $L_2$ penalty $\lambda_F\|\boldsymbol{\theta}_F\|_2^2$ in the joint objective.
Under these conditions, the following lemma provides an explicit finite-sample upper bound for the empirical Rademacher complexity of the function-on-function regression class.

\begin{lemma}
\label{lem:flr_rademacher_complexity}
Under Assumption~\ref{ass:flr_bounded}, the absolute empirical Rademacher complexity of the function-on-function regression class satisfies
\begin{equation*}
\widehat{\mathfrak R}^{\,\mathrm{abs}}_{n_{\mathrm{eff}}}(\mathcal F)
\le
2\sqrt{
\frac{R_F(1+C_d^2)}{n_{\mathrm{eff}}}
}.
\end{equation*}
\end{lemma}

Lemma~\ref{lem:flr_rademacher_complexity} shows that the complexity of the function-on-function regression class is controlled by the parameter bound $R_F$ and the design vector magnitude $C_d$, with explicit $n_{\mathrm{eff}}^{-1/2}$ decay. The basis dimensions $K_x$ and $K_y$ do not enter the bound explicitly, provided that $R_F$ and $C_d$ remain controlled.

\medskip

We then turn to the complexity of the GCN component. The resulting bound depends on the magnitude of the grid-based node features, the trainable parameters, and several fixed graph quantities. The following assumptions specify the boundedness and graph-regularity conditions required for the analysis~\citep{lv2021generalization}.

\begin{assumption}
\label{ass:gcn_params_bound}
There exist constants \(B_X>0\) and \(R_G>0\) such that the grid-based node features satisfy
\(\|\boldsymbol{x}_{j,t-l}\|_2 \le B_X\)
for all nodes \(j\) and forecast time points \(t=l+1,\ldots,T\), and the GCN parameters satisfy
\(\|\boldsymbol{\theta}_G\|_2^2
=
\|\boldsymbol{W}_G^{(1)}\|_F^2
+
\|\boldsymbol{W}_G^{(2)}\|_F^2
\le R_G\).
\end{assumption}

\begin{assumption}
\label{ass:gcn_filter_bound}
The graph convolution filter
\(
\boldsymbol{\bar A}=\boldsymbol{\widetilde{D}}^{-1/2}\boldsymbol{\widetilde A}\boldsymbol{\widetilde D}^{-1/2}
\)
has a finite maximum absolute eigenvalue. That is, there exists a
constant \(\Lambda_S>0\) such that
\(
\max_k |\lambda_k(\boldsymbol{\bar A})|
\le \Lambda_S .
\)
\end{assumption}

\begin{assumption}
\label{ass:gcn_neighbor_bound}
The graph used in the GCN component has uniformly bounded degree. That is,
there exists a constant \(q\in\mathbb N\) such that
\(
|N(i)|\le q
\)
for every node \(i\), where \(N(i)=\{j: A_{ij} \neq 0\}\) denotes the set of neighbors of node \(i\).
\end{assumption}

Assumption~\ref{ass:gcn_params_bound} controls the magnitudes of the GCN inputs and trainable parameters. The parameter bound is also consistent with the $L_2$ penalty $\lambda_G\|\boldsymbol{\theta}_G\|_2^2$ in the training objective. Assumption~\ref{ass:gcn_filter_bound} limits the spectral magnitude of the graph convolution filter. Intuitively, this condition limits how strongly the graph filter can amplify a signal during graph propagation. Assumption~\ref{ass:gcn_neighbor_bound} bounds the number of neighbors contributing to each node. Thus, $q$ provides an upper bound on the number of nodes directly connected to any given node. Under these conditions, Lemma~\ref{lem:gcn_rademacher_bound} provides an upper bound on the empirical Rademacher complexity of the function-valued GCN class.

\begin{lemma}
\label{lem:gcn_rademacher_bound}
Under Assumptions~\ref{ass:gcn_params_bound}--\ref{ass:gcn_neighbor_bound}, the absolute empirical Rademacher complexity of the GCN class satisfies
\begin{equation*}
\widehat{\mathfrak R}^{\,\mathrm{abs}}_{n_{\mathrm{eff}}}(\mathcal G)
\le
\frac{
4C_{\mathcal I}q^{3/2} B_XR_G\Lambda_S
\max_{r,s}|\bar A_{rs}|
}{
\sqrt{n_{\mathrm{eff}}}
},
\end{equation*}
where \(C_{\mathcal I}\) is the reconstruction constant and
\(\max_{r,s}|\bar A_{rs}|\) represents the largest absolute entry of the graph convolution filter.
\end{lemma}

Lemma~\ref{lem:gcn_rademacher_bound} shows that, for a fixed grid resolution $p$, the empirical Rademacher complexity of the function-valued GCN class also decreases at the rate $n_{\mathrm{eff}}^{-1/2}$. The bound depends on the trainable parameter bound $R_G$, the input bound $B_X$, the fixed graph quantities~$q$, $\Lambda_S$, and $\max_{r,s}|\bar A_{rs}|$, as well as the reconstruction constant $C_{\mathcal I}$. The reconstruction constant arises because the GCN produces a $p$-dimensional representation on the common observation grid, which is mapped back to $L_2(\mathcal U)$ through the reconstruction operator $\mathcal I_p$. The constant $C_{\mathcal I}$ may depend on the grid resolution $p$ and the reconstruction scheme. This differs from the scalar-output setting considered by \citet{lv2021generalization}, where no reconstruction from a grid representation to a function space is required.

\medskip

After establishing complexity bounds for both components, we now combine these results to derive an estimation error bound for the proposed estimator. For any \((\boldsymbol{\theta}_F,\boldsymbol{\theta}_G)\), define the empirical risk as
\(
\widehat{\mathcal R}(\boldsymbol{\theta}_F,\boldsymbol{\theta}_G)
=
\frac{1}{n_{\mathrm{eff}}}
\sum_{t=l+1}^{T}
\ell_{\boldsymbol{\theta}_F,\boldsymbol{\theta}_G}(\boldsymbol{Z}_t),
\)
and its population counterpart 
\(
\mathcal R(\boldsymbol{\theta}_F,\boldsymbol{\theta}_G)
=
\mathbb E\left[
\widehat{\mathcal R}(\boldsymbol{\theta}_F,\boldsymbol{\theta}_G)
\right].
\)
The corresponding empirical and population penalized objectives are
\begin{align*}
\mathcal L(\boldsymbol{\theta}_F,\boldsymbol{\theta}_G)
&=
\widehat{\mathcal R}(\boldsymbol{\theta}_F,\boldsymbol{\theta}_G)
+
\lambda_F\|\boldsymbol{\theta}_F\|_2^2
+
\lambda_G\|\boldsymbol{\theta}_G\|_2^2
+
\lambda_{\mathrm{orth}}
\mathcal P_{\mathrm{orth}}(\boldsymbol{\theta}_F,\boldsymbol{\theta}_G), \\
\mathcal L^p(\boldsymbol{\theta}_F,\boldsymbol{\theta}_G)
&=
\mathcal R(\boldsymbol{\theta}_F,\boldsymbol{\theta}_G)
+
\lambda_F\|\boldsymbol{\theta}_F\|_2^2
+
\lambda_G\|\boldsymbol{\theta}_G\|_2^2
+
\lambda_{\mathrm{orth}}
\mathcal P_{\mathrm{orth}}(\boldsymbol{\theta}_F,\boldsymbol{\theta}_G).
\end{align*}
Let 
\(
\widehat{\boldsymbol{\theta}} = ({\widehat{\boldsymbol{\theta}}}_F,\widehat{\boldsymbol{\theta}}_G)
\in \arg\min_{\boldsymbol{\theta}_F,\boldsymbol{\theta}_G} \mathcal L(\boldsymbol{\theta}_F,\boldsymbol{\theta}_G)
\)
and
\(
\boldsymbol{\theta}^{*} = (\boldsymbol{\theta}_F^*,\boldsymbol{\theta}_G^*) \in \arg\min_{\boldsymbol{\theta}_F,\boldsymbol{\theta}_G} \mathcal L^p(\boldsymbol{\theta}_F,\boldsymbol{\theta}_G).
\)
Here, \(\widehat{\boldsymbol{\theta}}\) is the empirical penalized estimator, and \(\boldsymbol{\theta}^*\) denotes a sample-dependent minimizer of \(\mathcal L^p\). We quantify estimation error by
\(
\mathcal L^p(\widehat{\boldsymbol{\theta}})-\mathcal L^p(\boldsymbol{\theta}^*)
\). Since the observations \(\boldsymbol{Z}_t\) are indexed by time, we use the Rademacher complexity bound for stationary sequences~\citep{mcdonald2011rademacher}. The following assumption specifies the stationarity condition used in our theoretical analysis.
\begin{assumption}
\label{ass:stationary}
The forecasting sequence \(\{\boldsymbol{Z}_t\}_{t=l+1}^{T}\) is stationary.
\end{assumption}

Previous studies have addressed nonstationarity in functional time series through the removal of deterministic trends \citep{martinez2021nonparametric} and the analysis of integrated processes using differencing and related testing procedures \citep{li2023nonstationary, seo2026testing}. In our theoretical analysis, we impose stationarity of the forecasting sequence \(\{\boldsymbol{Z}_t\}\) as a working assumption. Under this condition, we obtain the following high-probability estimation error bound.

\begin{theorem}
\label{thm:estimation_error}
For a fixed grid resolution $p$, under Assumptions~\ref{ass:overall_bounded}--\ref{ass:stationary} and the bounded reconstruction condition, with probability at least \(1-\delta\), the estimation error satisfies
\begin{equation*}
\begin{aligned}
\mathcal L^p(\widehat{\boldsymbol{\theta}})-\mathcal L^p(\boldsymbol{\theta}^*)
\le
\frac{1}{\sqrt{n_{\mathrm{eff}}}}
\Big[
8L_{\mathrm{lips}}
\sqrt{R_F(1+C_d^2)}
+
16 C_{\mathcal I} L_{\mathrm{lips}}
q^{3/2} B_X R_G \Lambda_S
\max_{r, s}|\bar A_{rs}|+
72L_{\mathrm{lips}}^2
\sqrt{2\log(2/\delta)}
\Big].
\end{aligned}
\end{equation*}
\end{theorem}

Theorem~\ref{thm:estimation_error} provides the central statistical guarantee for the proposed estimator: for a fixed grid resolution $p$, with probability at least $1-\delta$, the estimation error decreases at rate $n_{\mathrm{eff}}^{-1/2}$. The bound consists of three terms. First, the function-on-function regression class contributes $\sqrt{R_F(1+C_d^2)/n_{\mathrm{eff}}}$, controlled by the parameter bound $R_F$ and the design vector magnitude $C_d$. Second, the GCN class contributes $C_{\mathcal I}q^{3/2}B_XR_G\Lambda_S\max_{r,s}|\bar A_{rs}|/\sqrt{n_{\mathrm{eff}}}$, controlled by the parameter bound $R_G$, the input bound $B_X$, the reconstruction constant $C_{\mathcal I}$, and the fixed graph quantities $(q,\Lambda_S,\max_{r,s}|\bar A_{rs}|)$. Third, the concentration term is of order $\sqrt{\log(2/\delta)/n_{\mathrm{eff}}}$. Thus, for fixed $p$ and the fixed undirected graph considered in this paper, the estimation error decreases at rate $n_{\mathrm{eff}}^{-1/2}$ as the number of forecast time points increases.


\section{Monte Carlo Simulation Studies}\label{sec:simulation}

In this section, we assess the proposed GTFAM framework through simulation studies in a controlled setting where the true data-generating mechanism is known. This allows us to examine whether jointly modeling the temporal and graph components improves forecasting accuracy over using either one alone.

\subsection{Data generation mechanism}\label{sec:4.1}

We generate spatiotemporal functional data for \(N\) nodes observed over \(T\) time points. For each node \(i=1,\dots,N\) and time point \(t=1,\dots,T\), the functional covariate $X_{i,t}(s)$ is constructed from a low-dimensional basis expansion
\begin{equation*}
X_{i,t}(s) = \mu_i+\sum_{k=1}^{K_{\mathrm{cos}}} C_{i,t,k}\phi_k(s)+\zeta_{i,t}(s),
\end{equation*}
where \(\mu_i\) is the node-specific intercept shift, $\zeta_{i,t}(s)$ is a small Gaussian perturbation on the grid, and
$\boldsymbol{C}_{i,t}=(C_{i,t,1},\dots,C_{i,t,K_{\mathrm{cos}}})^\top$ is the coefficient vector. We use cosine basis functions
$\{\phi_k\}_{k=1}^{K_{\mathrm{cos}}}$ on the domain $\mathcal{U}=[0,1]$ to obtain a smooth basis expansion. To introduce temporal dependence, the coefficient vectors evolve according to an autoregressive process
\(
\boldsymbol{C}_{i,t} = \phi_{\mathrm{time}}\, \boldsymbol{C}_{i,t-1} + \boldsymbol{w}_{i,t},
\)
where $\boldsymbol{w}_{i,t} \sim \mathcal N(\boldsymbol{0}, \sigma_x^2 \boldsymbol{I})$ are i.i.d.\ Gaussian innovations.

For the target node \(i_0\), we generate the temporal component \(F_{i_0,t}(u)\) from its own lagged functional covariate through a linear function-on-function regression operator:
\begin{equation}
F_{i_0,t}(u) = \int_{\mathcal{U}}
X_{i_0, t-l}(s)\beta_{\mathrm{F}}(s,u)\,ds, \qquad t=l+1,\dots,T,
\label{eq:temporal_sim}
\end{equation}
where \(l\) is the lag and \(\beta_{\mathrm{F}}(s,u)\) is a smooth coefficient surface.

To introduce nonlinear cross-node dependence, we generate the graph component \(G_{i_0,t}(u)\) through a nonlinear transformation of neighboring nodes' lagged functional covariates.  Specifically, for each non-target node \(j\neq i_0\), we first apply a smooth bivariate coefficient surface 
\(\beta_{\mathrm{G}}(s,u)\) to \(X_{j, t-l}(s)\) and then apply a nonlinear activation function \( h(\cdot) \), resulting in 
\begin{equation}
G_{i_0,t}(u) = \gamma \sum_{j\neq i_0} A^{(2)}_{i_0 j} \,h\!\left(
\int_{\mathcal{U}} X_{j,t-l}(s)\beta_{\mathrm{G}}(s,u)\,ds
\right), \qquad t=l+1,\dots,T, \label{eq:spatial_sim}
\end{equation}
where \(\gamma>0\) rescales the magnitude of the graph component, and $A^{(2)}_{i_0 j}$ is the $(i_0, j)$\textsuperscript{th} entry of the second-order extended adjacency matrix
\(
\boldsymbol{A}^{(2)} = \boldsymbol{A} + \kappa\, \boldsymbol{A}^2.
\)
Here, $\boldsymbol{A}$ is the prespecified adjacency matrix, and $\kappa$ controls the contribution of two-hop neighbors. This allows both direct and two-hop neighbors to influence the target node. We use the centered hyperbolic tangent activation $h(z)=\tanh\bigl((z-\bar z)/1.5\bigr)$ to introduce nonlinearity into the graph component. 

Finally, we generate the response curve for target node \(i_0\) by combining the temporal component in \eqref{eq:temporal_sim} and the graph component in \eqref{eq:spatial_sim} with independent Gaussian noise \(\varepsilon_{i_0,t}(u)\sim \mathcal N(0,\sigma_y^2)\) on the observation grid, i.e.
\begin{equation*}
Y_{i_0,t}(u) = F_{i_0,t}(u) + G_{i_0,t}(u) + \varepsilon_{i_0,t}(u), \qquad t=l+1,\dots,T.
\end{equation*}

\subsection{Simulation settings and results}

In all simulations, functional observations are generated for $N$ nodes over $T$ time points on the same observation grid. For each simulated dataset, we forecast the response curves at target node $i_0$ using lags $l \in \{1,3,5,10\}$. After accounting for the lag, the available forecast time points are split chronologically into training, validation, and test sets. Approximately $60\%$ of them are used for model fitting, $20\%$ for tuning, and the remaining $20\%$ for final evaluation. For each setting, we conduct 100 Monte Carlo replications.

We consider two network regimes. In the sparse-network regime, each undirected edge is included independently with probability $p_{\mathrm{edge}}=0.1$, whereas in the dense-network regime the edge probability is $p_{\mathrm{edge}}=0.5$. Conditional on the edge being present, its weight is drawn independently from $\mathrm{Unif}(0.2, 1.0)$. The adjacency matrix $\boldsymbol{A}$ is symmetric with zero diagonal entries. The simulation settings are summarized in Table~\ref{tab:sim_settings}.

\begin{table}[!htb]
\centering
\caption{Configurations of the simulation settings}\label{tab:sim_settings}
\setlength{\tabcolsep}{20pt}
\begin{tabular}{@{}cccc@{}}
\toprule
Settings & $p_{\mathrm{edge}}$ & $(N,T)$ & Lags $l$ \\
\midrule
1--4 & 0.5 & $(50,50), (50,100), (100,100), (100,150)$
     & $\{1,3,5,10\}$ \\
5--8 & 0.1 & $(50,50), (50,100), (100,100), (100,150)$
     & $\{1,3,5,10\}$ \\
\bottomrule
\end{tabular}
\end{table}

We compare the proposed GTFAM with several benchmark methods. Two benchmarks correspond to its individual components: a temporal-only function-on-function linear regression (FLR) and a graph-only graph convolutional network (GCN). These learning-based methods are tuned using the same grid-search protocol and validation-based selection criterion as GTFAM. In addition, we consider three functional time series forecasting methods: univariate functional time series (UFTS) \citep{hyndman2009199}, high-dimensional functional principal component analysis (HDFPCA) \citep{gao2019high}, and high-dimensional functional factor models (HDFFM) \citep{tavakoli2023factor}. Their tuning parameters are selected using the validation set or method-specific selection criteria. All methods are evaluated on the test set. Forecasting performance is assessed using the Mean Absolute Forecast Error (MAFE) and Mean Squared Forecast Error (MSFE), defined respectively by
\begin{align}
\mathrm{MAFE}_i &= \frac{1}{n_i^{\mathrm{test}}}
\sum_{t \in \mathcal{T}_i^{\mathrm{test}}}
\int_{\mathcal{U}} \bigl|Y_{i,t}(u) - \widehat{Y}_{i,t}(u)\bigr|\, du,
\label{eq:mafe}\\
\mathrm{MSFE}_i &= \frac{1}{n_i^{\mathrm{test}}}
\sum_{t \in \mathcal{T}_i^{\mathrm{test}}}
\int_{\mathcal{U}} \bigl(Y_{i,t}(u) - \widehat{Y}_{i,t}(u)\bigr)^2\, du,  \label{eq:msfe}
\end{align}
where $\mathcal{T}_{i}^{\mathrm{test}}$ denotes the set of test forecast time points for the target node, and $n_{i}^{\mathrm{test}}$ is the number of test forecast time points.

\begin{figure}[!htbp]
\centering
\includegraphics[width=0.98\textwidth]{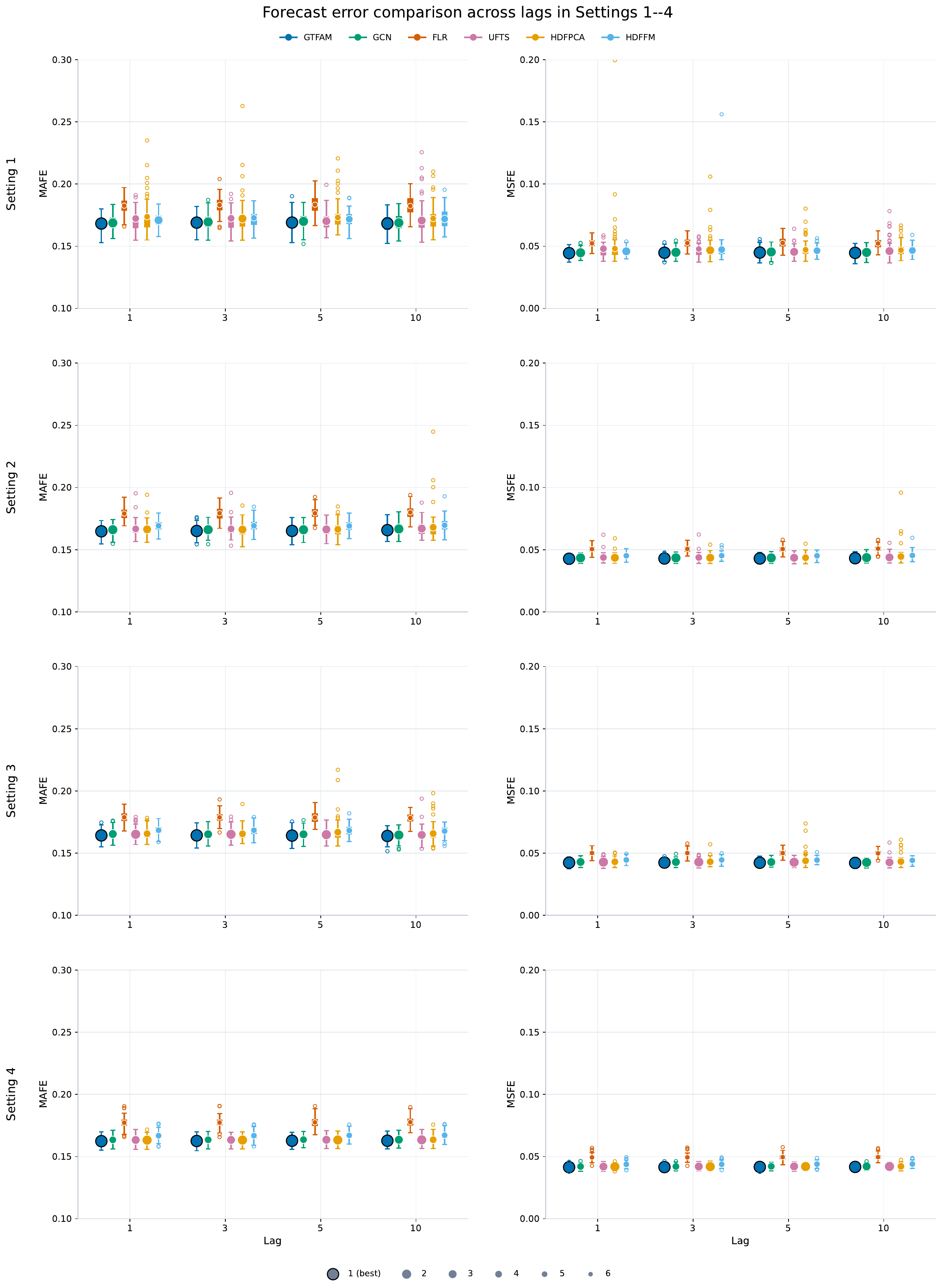}
\caption{\small Distributions of test MAFE and MSFE across 100 Monte Carlo replications for Settings 1--4 with $p_{\mathrm{edge}}=0.5$.}
\label{fig:sim_dense_settings1_4}
\end{figure}

Figure~\ref{fig:sim_dense_settings1_4} displays the distributions of test MAFE and MSFE across 100 Monte Carlo replications for Settings 1--4 at lags \(l=1,3,5,10\) under the dense-network regime with \(p_{\mathrm{edge}}=0.5\). The four rows in Figure~\ref{fig:sim_dense_settings1_4} correspond to Settings 1--4 respectively, with the left and right panels showing MAFE and MSFE. In the figure, solid circles denote the mean errors, thick vertical lines represent the interquartile ranges, thin vertical lines represent the Tukey whiskers, and hollow circles indicate outliers. The size of solid circles indicates the method ranking within each setting and lag, with larger circles representing lower mean error. The method with the lowest mean error is highlighted by a black outline. The corresponding numerical summaries for each method and lag, together with the complete results for the sparse-network regime with \(p_{\mathrm{edge}}=0.1\), are provided in the Supplementary Material.

From Figure~\ref{fig:sim_dense_settings1_4} we observe that across all the four dense-network settings, GTFAM achieves the lowest mean MAFE and MSFE. GCN consistently outperforms FLR, while GTFAM provides further improvements. This suggests that combining temporal and network information can improve forecasting accuracy. Among the functional time series benchmarks, UFTS and HDFPCA show competitive performance, whereas HDFFM generally produces larger errors, particularly in Settings 2--4.

Mean forecasting errors generally decrease as $N$ and $T$ increase and remain relatively stable across the lags considered. Although the improvements over some benchmarks are modest, GTFAM consistently achieves the best mean forecasting accuracy in the dense-network settings. The supplementary results under the sparse-network regime show similar overall patterns, supporting the consistent forecasting performance of GTFAM across different simulation settings.

\section{Application to Subnational Age-Specific Mortality}\label{sec:application}

In this section, we apply the proposed GTFAM framework to the Japanese subnational age-specific mortality data obtained from the \citet{JMD}.  We use annual mortality data for all prefectures in Japan ($N=47$) over the period 1973--2022 ($T=50$). For each prefecture \(i=1,\ldots,N\) and each year \(t=1,\ldots,T\), mortality rates are recorded over a common age domain $\mathcal{U}$. Each prefecture is a node, and its annual mortality curves forms a node-specific functional time series. Together with the prefecture-level graph, the 47 node-specific functional time series constitute a network-linked functional time series.

Mortality trajectories exhibit strong temporal persistence within each prefecture, as the mortality pattern in one year is closely related to that in previous years. Meanwhile, mortality dynamics may also exhibit cross-prefecture dependence due to geographical proximity or other forms of spatial interaction. The coexistence of persistent within-node temporal dynamics and structured cross-node dependence allows us to examine whether network information provides predictive value beyond each node's own functional information.

Since mortality data become sparse at very old ages, especially beyond age 100, smoothing is essential before model fitting. Specifically, for each prefecture, we first smooth the age-specific mortality rates using the \texttt{demography} package in \textsf{R}~\citep{demography}. This step regularizes the raw age profiles and reduces irregular fluctuations, particularly at ages where the observed mortality rates may be unstable due to small population counts or limited observations. After smoothing, we apply a logarithmic transformation to the mortality rates. That is, if \(m_{i,t}(u)\) denotes the smoothed mortality rate at age \(u\) for prefecture \(i\) in year \(t\), then the functional response used in our analysis is defined as $Y_{i,t}(u)=\log_{10} m_{i,t}(u)$. This transformation helps stabilize variability across ages and years and makes mortality trajectories more comparable across prefectures~\citep{shang2017grouped, gao2019high}. As a result, each $Y_{i,t}(\cdot)$ is treated as a smooth functional response observed on the common age grid.

\begin{figure}[!htb]
\centering
\includegraphics[width=\textwidth]{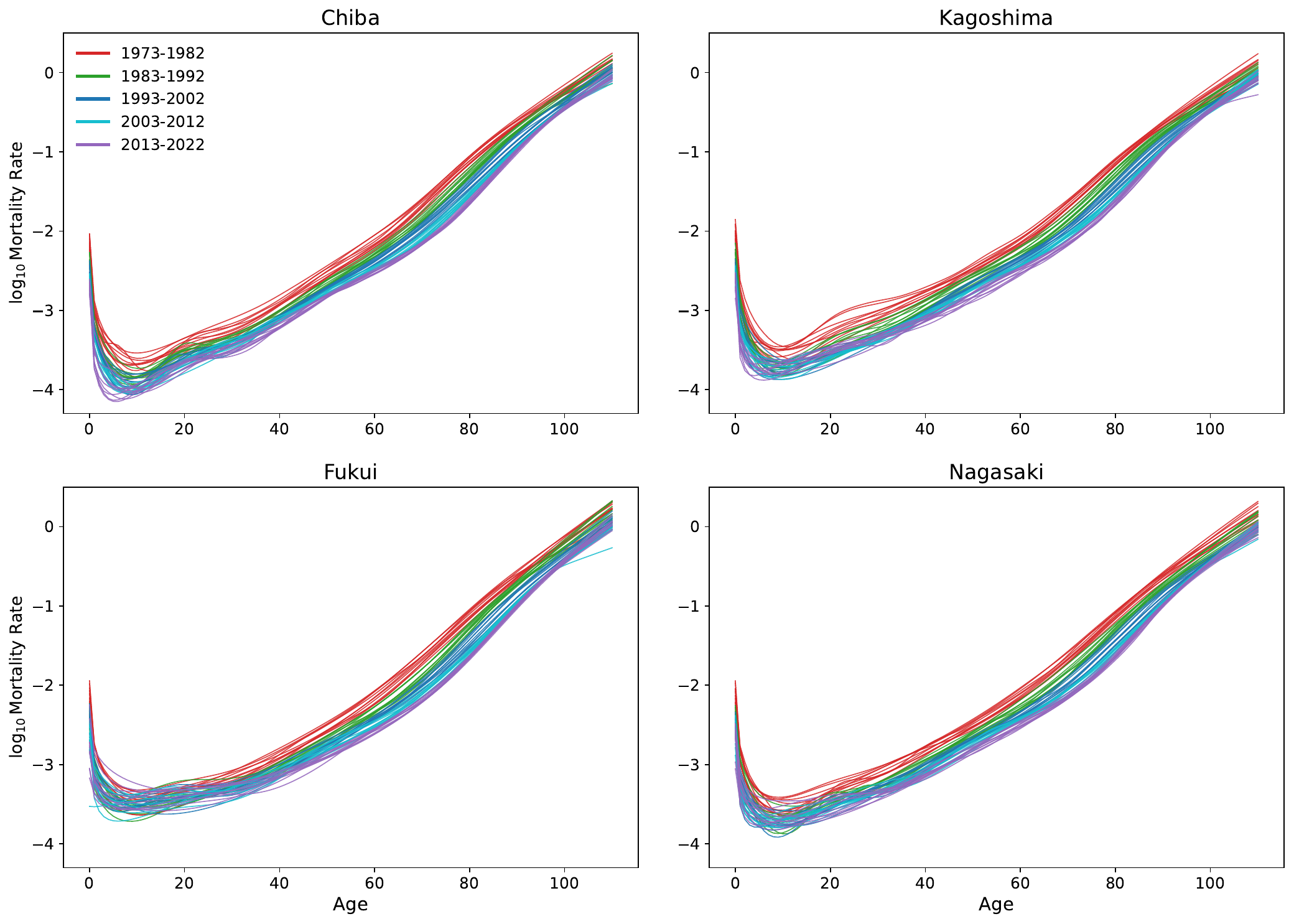}
\caption{\small Smoothed log-mortality curves from 1973 to 2022 for four randomly selected prefectures in Japan.}
\label{fig:japan_log_mortality_4pref}
\end{figure}

As an illustration, Figure~\ref{fig:japan_log_mortality_4pref} shows the resulting log-mortality curves $Y_{i,t}(u)$ for four randomly selected prefectures in Japan. The curves have similar shapes across ages, while the more recent curves generally lie below the earlier ones, indicating a long-term decline in mortality. At the same time, noticeable differences remain across prefectures in both the overall levels and local shapes of the curves. These patterns suggest that the data contain both strong temporal structure and regional heterogeneity.

In this application, we use lagged log-mortality curves as functional predictors, setting $X_{j,t-l}(s)=Y_{j,t-l}(s)$ for every prefecture $j$. For a target node $i$, the temporal component uses its own lagged curve $X_{i,t-l}$, and the graph component uses the lagged curves from the remaining 46 prefectures, $\{X_{j,t-l}:j\neq i\}$. The graph inputs are evaluated on the common age grid, so that each feature coordinate corresponds to the same age across nodes. The same formulation also accommodates other lagged functional covariates, as illustrated in Section~\ref{sec:simulation}. Cross-node relationships are represented by a fixed, symmetric weighted adjacency matrix \(\boldsymbol{A}\in\mathbb{R}^{47\times47}\). Motivated by distance-based weighting in functional regression~\citep{yamanishi20038, romano2025developments}, we construct its weights by applying a Gaussian kernel to pairwise geographic distances measured in kilometers. This yields a fully connected graph, with larger weights assigned to geographically closer prefectures.

\subsection{Forecasting evaluation}\label{subsec:forecasting_evaluation}

\begin{figure}[!htb]
\centering
\begin{tikzpicture}[
    x=0.095\linewidth,
    y=1cm,
    font=\small
]

\fill[blue!15]   (0,0) rectangle (7,1.1);
\fill[orange!20] (7,0) rectangle (9,1.1);
\fill[green!20]  (9,0) rectangle (10,1.1);

\draw (0,0) rectangle (10,1.1);
\draw (7,0) -- (7,1.1);
\draw (9,0) -- (9,1.1);

\node[align=center] at (3.5,0.55) {Training\\70\%};
\node[align=center] at (8,0.55)   {Validation\\20\%};
\node[align=center] at (9.5,0.55) {Test\\10\%};

\draw[-{Stealth[length=2mm]},thick]
    (0,-0.45) -- (10,-0.45);

\node[anchor=west] at (0,-0.75) {$t=l+1$};
\node at (5,-0.75) {Chronological order};
\node[anchor=east] at (10,-0.75) {$t=T=50$};

\end{tikzpicture}
\caption{\small Chronological split of predictor--response pairs into training, validation, and test sets.}
\label{fig:application_split}
\end{figure}
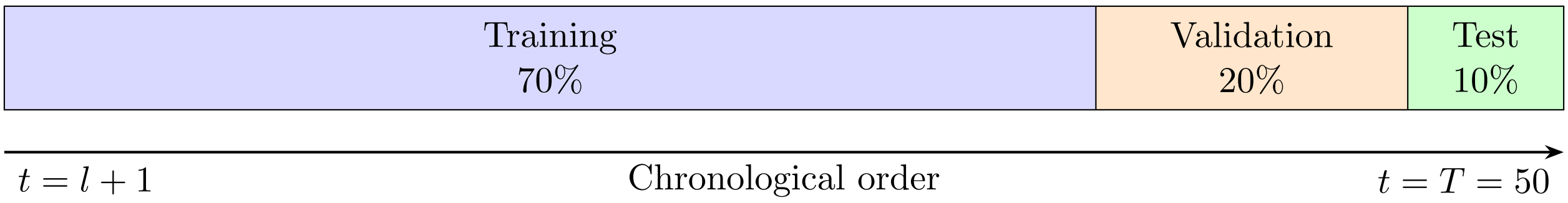

We first evaluate the forecasting performance of GTFAM and the competing methods on the held-out test set. For each target prefecture \(i\) and a fixed lag \(l\), the supervised sample consists of \(n_{\mathrm{eff}}=50-l\) predictor--response pairs indexed by $t=l+1,\ldots,T$. With only 50 annual curves per prefecture, we use a larger training proportion than in the simulation study. We partition these pairs chronologically, using the first 70\% as the training set, the next 20\% as the validation set, and the final 10\% as the test set. Figure~\ref{fig:application_split} illustrates this chronological split.

\begin{figure}[!htbp]
    \centering
    \includegraphics[width=1\textwidth]{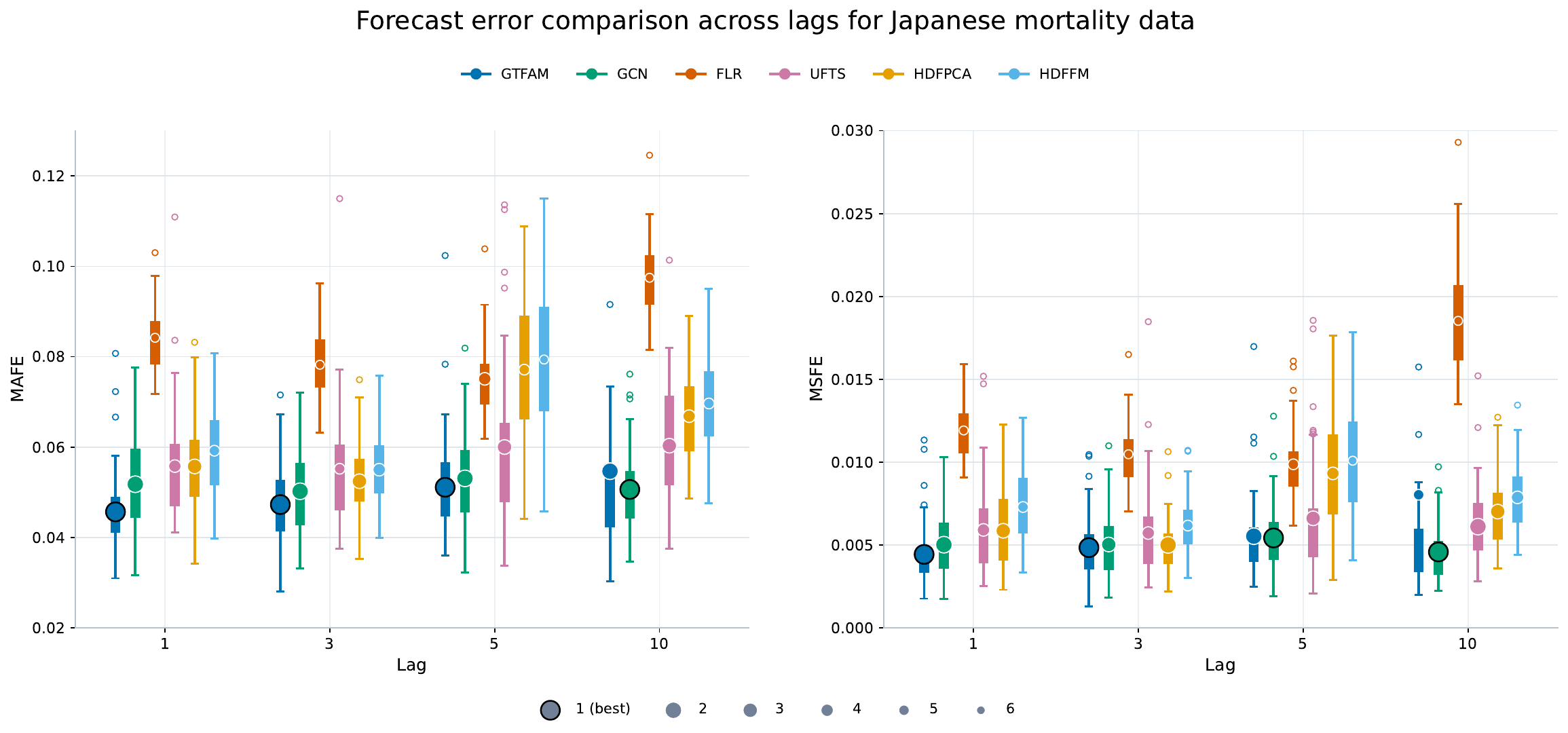}
    \caption{\small Distributions of test MAFE and MSFE across 47 Japanese prefectures at lags \(l=1,3,5,10\).}
    \label{fig:japan_results}
\end{figure}

We compare GTFAM with the same benchmark methods and use the same tuning procedures as in the simulation study. Forecasting performance is assessed using MAFE and MSFE defined in~\eqref{eq:mafe} and~\eqref{eq:msfe}, respectively. Figure~\ref{fig:japan_results} presents the distributions of these test errors across the 47 prefectures at lags \(l=1,3,5,10\), while the detailed mean and median values for each method and lag are provided in the Supplementary Material.

GTFAM has the lowest mean MAFE and MSFE at lags \(l = 1,3\). At lag \(l = 5\), its mean MAFE remains the lowest, and its mean MSFE is slightly higher than GCN’s. At lag \(l = 10\), GCN achieves the lowest mean errors for both measures. The results in the Supplementary Material further show that GTFAM achieves the lowest median MAFE and MSFE across all four lags, tying with GCN for the lowest median MSFE at lag \(l = 5\). 
Compared with the temporal-only FLR model, GTFAM yields lower mean and median MAFE and MSFE at every lag, suggesting that cross-prefecture information may provide additional predictive value. Relative to the functional time series benchmarks, GTFAM achieves lower mean errors at lags \(l = 1,3,5\). However, at lag \(l = 10\), its mean MSFE is higher than those of UFTS, HDFPCA, and HDFFM, despite its lower median errors.

\begin{figure}[!htb]
    \centering
    \includegraphics[width=1\textwidth]{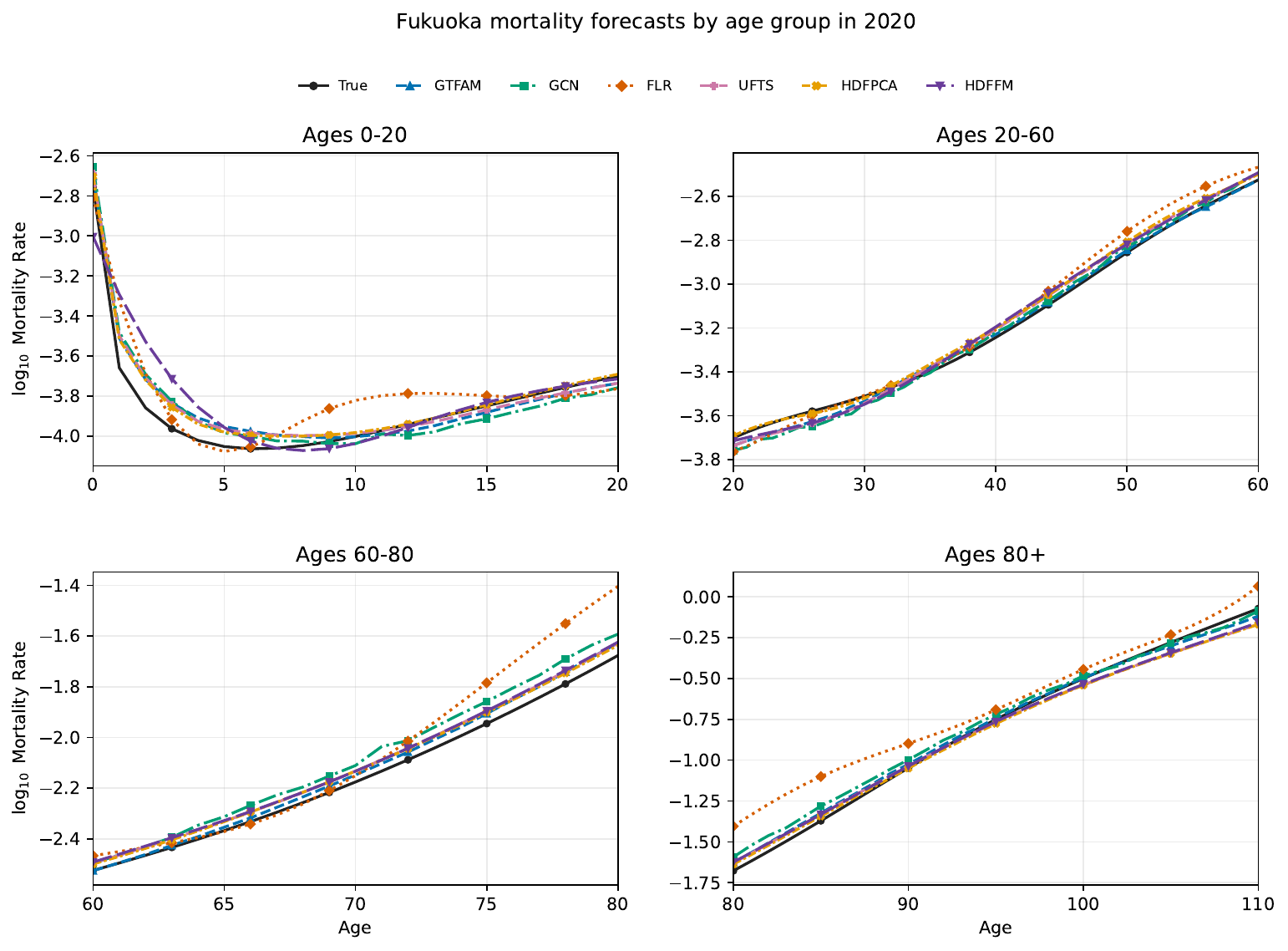}
    \caption{\small Observed and forecast log-mortality curves for Fukuoka in 2020 by age group at lag \(l=1\).}
    \label{fig:fukuoka_age_groups}
\end{figure}

For a curve-level illustration, Figure~\ref{fig:fukuoka_age_groups} compares the observed and forecast log-mortality curves for Fukuoka in 2020 at lag \(l=1\) across four age groups. Over ages 0--20, all six methods capture the initial decline and low mortality levels during childhood, with HDFPCA providing the closest overall fit. Over ages 20--80, GTFAM tracks the observed curve most closely overall, although all six methods produce similar forecasts over ages 20--60. FLR's overestimation becomes more pronounced toward age 80. For ages 80 and above, GTFAM continues to follow the observed curve closely, with GCN also performing well at the oldest ages. FLR generally overestimates mortality in this group, whereas HDFPCA, HDFFM, and UFTS slightly underestimate it near the upper age boundary.

\subsection{Conformal prediction}\label{subsec:conformal_prediction}

We further quantify the predictive uncertainty of GTFAM using split conformal prediction \citep{lei2018distribution}. Following the chronological data partition described in Figure~\ref{fig:application_split}, we use the validation residuals to determine the widths of the conformal prediction bands for the test set. For a given prefecture and lag, we compute the age-specific standard deviation of the validation residuals and use it to standardize the absolute residuals. The maximum standardized absolute residual over the age domain defines the nonconformity score for each validation curve \citep{diquigiovanni2022conformal}. We then compute $\widehat{q}_{0.95}$ as the empirical 95th percentile of these scores separately for each prefecture and lag. The prediction band for a test curve is constructed as
\begin{equation*}
\widehat{\mathcal{C}}_{i,t}(u)
=
\left[
\widehat{Y}_{i,t}(u)-\widehat{q}_{0.95}\widehat{\gamma}_{i}(u),
\;
\widehat{Y}_{i,t}(u)+\widehat{q}_{0.95}\widehat{\gamma}_{i}(u)
\right],
\end{equation*}
where $\widehat{\gamma}_{i}(u)$ denotes the age-specific standard deviation of the validation residuals. The prefecture and lag indices of \(\widehat{q}_{0.95}\) are suppressed for simplicity. This construction allows the width of the band to vary across ages.

\begin{figure}[htbp]
    \centering
    \includegraphics[width=1\textwidth]{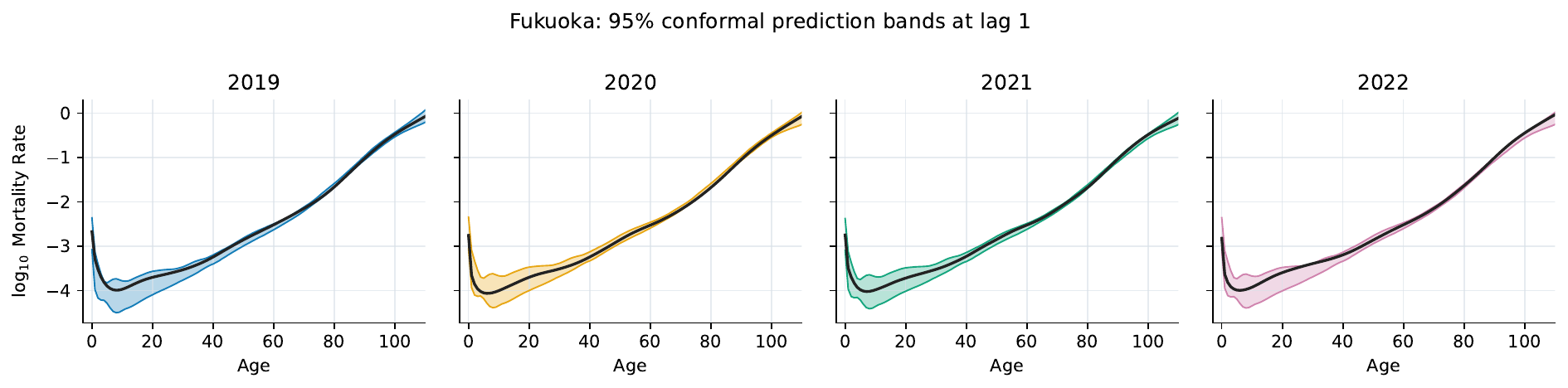}
    \caption{\small Observed log-mortality curves and 95\% conformal prediction bands for Fukuoka during 2019--2022 at lag $l=1$. Black lines represent the observed curves, and the shaded regions denote the conformal prediction bands.}
    \label{fig:fukuoka_conformal_lag1}
\end{figure}

We evaluate the prediction bands using Empirical Coverage Probability (ECP), defined as the proportion of observed test values that fall within the corresponding prediction bands. Table~\ref{tab:japan_conformal_95} reports the average ECP across the 47 prefectures, which ranges from 0.9500 to 0.9560 across the four lags and remains close to the nominal 95\% coverage level. Figure~\ref{fig:fukuoka_conformal_lag1} shows the 95\% prediction bands for Fukuoka during 2019--2022 at lag $l=1$. The observed curves generally fall within the prediction bands, which are wider at younger ages and narrower over most of the adult age range. 

\begin{table}[H]
\centering
\caption{Empirical coverage of GTFAM prediction bands at the 95\% nominal level.}
\label{tab:japan_conformal_95}
\small
\begin{tabular*}{0.9\textwidth}{@{\extracolsep{\fill}}lcccc@{}}
\toprule
Lag & $1$ & $3$ & $5$ & $10$ \\
\midrule
ECP & 0.9500 & 0.9539 & 0.9560 & 0.9502 \\
\bottomrule
\end{tabular*}
\end{table}

\subsection{Model interpretation}
\label{subsec:model_interpretation}

\begin{figure}[htbp]
    \centering
    \includegraphics[width=1\textwidth]{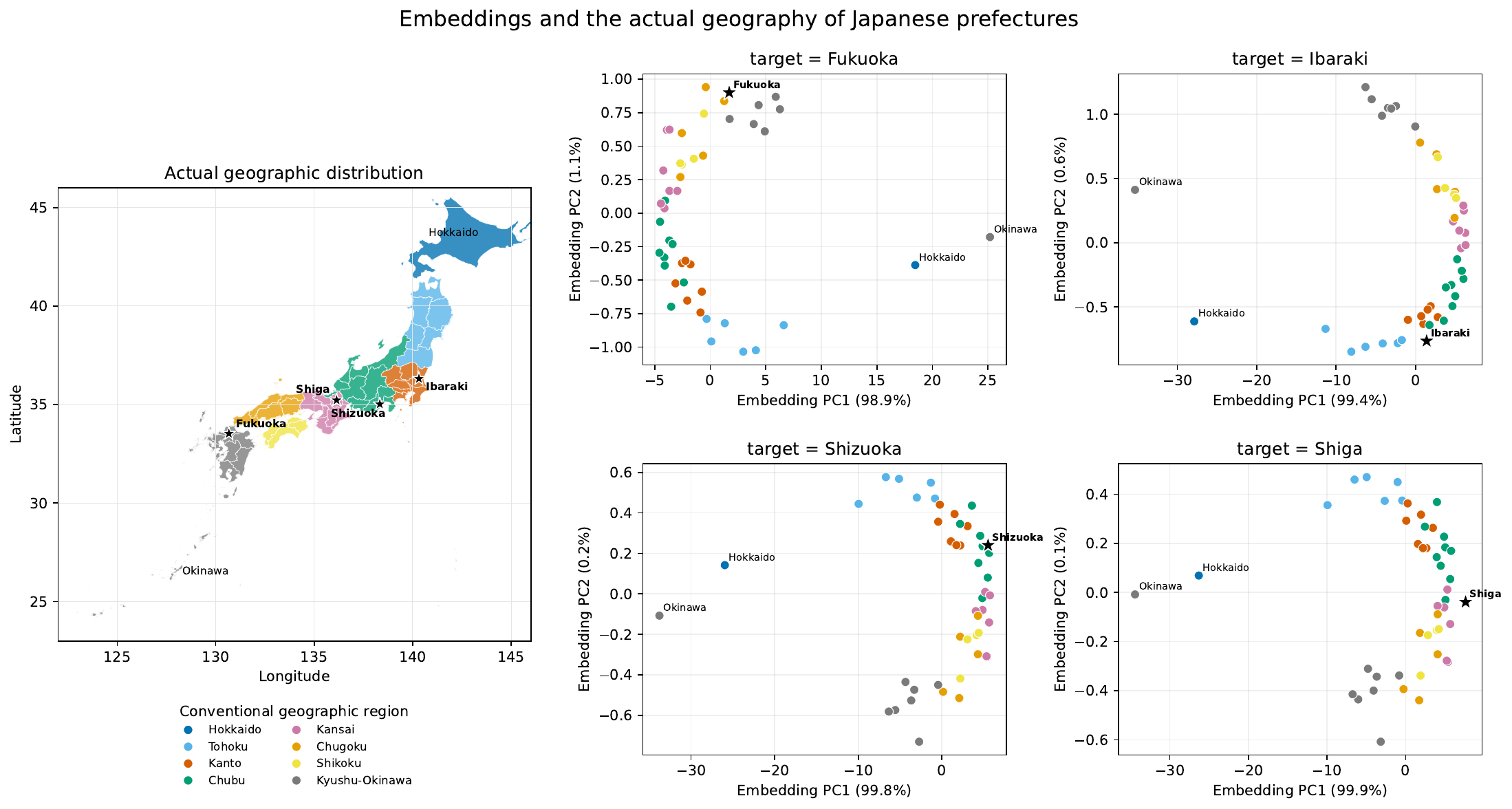}
    \caption{\small Actual geographic distribution of Japanese prefectures and PCA projections of the graph embeddings learned by GTFAM for four selected target prefectures. Colors denote conventional geographic regions. Black stars mark the four selected prefectures on the map and the corresponding target prefecture in each embedding panel.}
    \label{fig:embedding_geography}
\end{figure}

Beyond its forecasting performance, GTFAM provides an interpretable representation of cross-prefecture dependence. The left panel of Figure~\ref{fig:embedding_geography} shows the actual geographic distribution of the 47 Japanese prefectures. The four right-hand panels present two-dimensional principal component analysis (PCA) projections of the graph embeddings learned for four selected target prefectures: Fukuoka, Ibaraki, Shizuoka, and Shiga. In each embedding panel, the horizontal and vertical axes represent the first and second principal components, respectively. Colors indicate the eight conventional geographic regions of Japan and are used consistently in both the geographic map and the PCA projections.

In the PCA projections, prefectures from the same conventional region tend to lie near one another. For example, Fukuoka is located near the Kyushu--Okinawa prefectures, Ibaraki near the Kanto group, Shizuoka among the Chubu prefectures, and Shiga among the Kansai group. Moreover, Hokkaido and Okinawa, which are geographically separated from the main island regions, appear as isolated points in all embedding panels. These patterns suggest that the learned graph embeddings retain some of the geographic structure encoded in the prefecture-level adjacency matrix \(\boldsymbol{A}\in\mathbb{R}^{47\times47}\). 

\begin{figure}[!htb]
    \centering
    \includegraphics[width=1\linewidth]{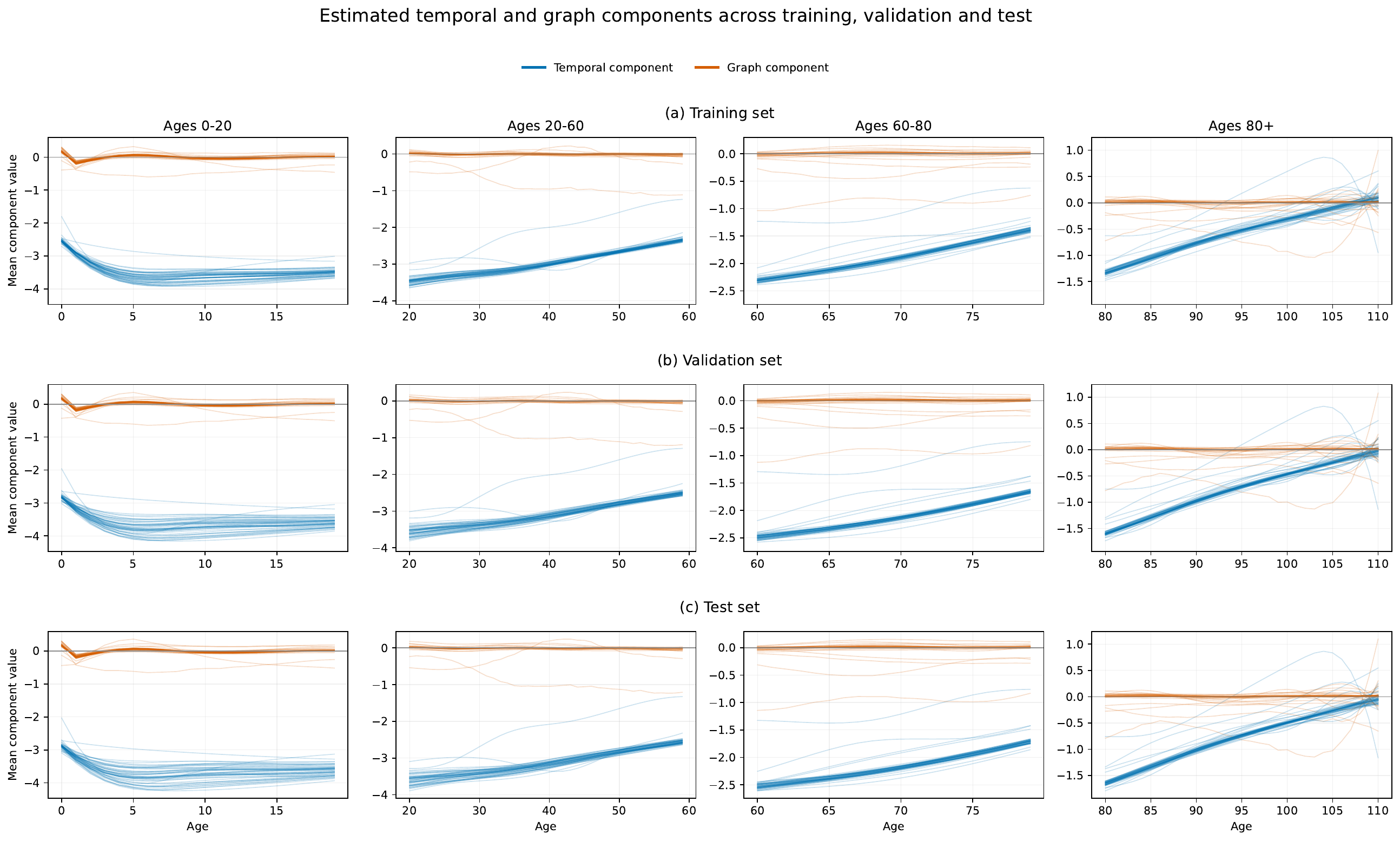}
    \caption{\small Estimated temporal and graph components for 47 Japanese prefectures. Each curve represents the mean component estimate for one prefecture in the corresponding data subset. Rows correspond to the training, validation, and test sets, and columns to age groups 0--20, 20--60, 60--80, and 80+.}
    \label{fig:temporal_graph_components}
\end{figure}

We next examine the temporal and graph components estimated by GTFAM. Figure~\ref{fig:temporal_graph_components} presents the mean component curves for all 47 Japanese prefectures in the training, validation, and test sets, grouped into four age groups. The temporal component captures the main age-related structure, with strongly negative values at younger and middle ages that generally increase toward zero at older ages. By contrast, the graph component remains close to zero over most of the age domain but provides adjustments that vary across prefectures and ages. At the youngest ages, it is initially positive, then falls sharply below zero before returning toward zero. For some prefectures, the graph component deviates noticeably from zero at ages 80 and above. Moreover, the component curves display broadly similar patterns across the training, validation, and test sets, suggesting that the estimated decomposition is reasonably stable across these three subsets.

This decomposition highlights an important strength of our approach. GTFAM offers a unified framework for network-linked functional data, which exhibit both functional structure and cross-node dependence. A conventional GCN may achieve similar forecasting accuracy, but it blends temporal and network information in a single forecast, so the two effects cannot be disentangled. By contrast, GTFAM separates these two sources of predictive signal, providing a more interpretable representation of the forecasting mechanism for this class of network-linked functional time series.

\FloatBarrier

\section{Conclusion}\label{sec:conclusion}

In this paper, we proposed GTFAM, an additive forecasting model for network-linked functional time series that combines a temporal component based on function-on-function regression with a graph component. The temporal component captures within-node dependence through the target node’s own functional predictor, while the graph component aggregates functional information from other nodes through the underlying network.

A key feature of GTFAM is its interpretable additive decomposition, which makes the temporal and graph contributions explicit. To reduce overlap between the two components, we introduced a soft orthogonality penalty and showed that it promotes separation between the temporal and graph components as its tuning parameter increases. Under the stated regularity conditions, we also established an estimation error bound of order $O_p(n_{\mathrm{eff}}^{-1/2})$ by controlling the complexities of the functional regression and graph convolutional network classes separately.

The simulation studies show that jointly modeling temporal and graph contributions can improve forecasting accuracy, with GTFAM achieving the lowest mean MAFE and MSFE in most settings. The Japanese prefecture-level mortality application provides complementary empirical evidence, with GTFAM achieving competitive forecasting performance, particularly at shorter lags. Beyond forecasting accuracy, the estimated components illustrate their respective contributions to the forecasts, while the learned graph embeddings retain some of the geographic structure encoded by the adjacency matrix. Conformal prediction results further show that the empirical coverage is close to the nominal 95\% level across all four lags.

There are several ways in which the current methodology can be extended. For example, we could relax the assumption of a fixed adjacency matrix by allowing network connections and weights to evolve over time. Another direction is to develop conformal calibration methods that account for both temporal and network dependence and provide theoretical coverage guarantees for functional prediction bands. We leave these extensions for future work.

\def\UrlFont{\tt}
\bibliographystyle{agsm}
\bibliography{references}

\end{document}


\maketitle

\setstretch{1.7}
\setcounter{section}{0}
\setcounter{equation}{0}
\setcounter{figure}{0}
\setcounter{table}{0}
\renewcommand{\thesection}{S\arabic{section}}
\renewcommand{\theequation}{S\arabic{equation}}
\renewcommand{\thefigure}{S\arabic{figure}}
\renewcommand{\thetable}{S\arabic{table}}

\noindent
The Supplementary Material is organized as follows. 
\begin{description}
\item Section~\ref{sec:supp_proofs} presents the derivation of the B-spline representation of the temporal component, followed by proofs of the theoretical results, including the convergence of the orthogonality penalty to zero, Rademacher complexity bounds, and the finite-sample estimation error bound.
\item Section~\ref{sec:supp_simulation} presents simulation results under dense and sparse network settings, reporting the mean and median MAFE and MSFE for each setting and lag, together with convergence diagnostics for GTFAM.
\item Section~\ref{sec:supp_application} reports detailed forecasting results for the Japanese prefecture-level age-specific mortality application.
\end{description}

\section{Derivations and Proofs}\label{sec:supp_proofs}

\subsection{Derivation of Equation~(\ref{eq:final_fa})}

The temporal component in~\eqref{eq:model} is given by
\begin{equation*}
F_{i,t}(u) = \alpha(u) + \int_{\mathcal{U}} X_{i,t-l}(s)\beta(s,u)\,ds.
\end{equation*}
Substituting the B-spline basis expansions introduced in Section~\ref{sec:basis} into the temporal component yields
\begin{equation*}
\begin{aligned}
F_{i,t}(u) &\approx \boldsymbol{\mu}^{\top} \boldsymbol{\psi}(u)
+ \int_{\mathcal{U}} \left\{\boldsymbol{c}_{i,t-l}^{\top}\boldsymbol{\phi}(s)
\right\}\left\{\boldsymbol{\phi}(s)^{\top}\boldsymbol{B}\boldsymbol{\psi}(u)
\right\}\,ds \\
&=\boldsymbol{\mu}^{\top}\boldsymbol{\psi}(u) + \boldsymbol{c}_{i,t-l}^{\top}
\left\{\int_{\mathcal{U}}\boldsymbol{\phi}(s)\boldsymbol{\phi}(s)^{\top}
\,ds\right\}\boldsymbol{B}\boldsymbol{\psi}(u).
\end{aligned}
\end{equation*}
Define the Gram matrix of the predictor basis as
$
\boldsymbol{M} = \int_{\mathcal{U}} \boldsymbol{\phi}(s) \boldsymbol{\phi}(s)^{\top}\,ds,
$
whose $(k,\ell)$-th entry is
$
M_{k\ell}
=
\int_{\mathcal{U}}
\phi_k(s)\phi_\ell(s)\,ds.
$
It follows that
\begin{equation*}
F_{i,t}(u)
\approx
\boldsymbol{\mu}^{\top}
\boldsymbol{\psi}(u)
+
\boldsymbol{c}_{i,t-l}^{\top}
\boldsymbol{M}
\boldsymbol{B}
\boldsymbol{\psi}(u).
\end{equation*}
Using the symmetry of $\boldsymbol{M}$, we obtain
\begin{equation*}
F_{i,t}(u)
\approx
\left(
\boldsymbol{\mu}
+
\boldsymbol{B}^{\top}
\boldsymbol{M}
\boldsymbol{c}_{i,t-l}
\right)^{\top}
\boldsymbol{\psi}(u).
\end{equation*}

\subsection{Proof of Proposition \ref{prop:orth_penalty_vanishes}}
\begin{proof}
For simplicity, define $\mathcal{L}_1(\boldsymbol{\theta}_F,\boldsymbol{\theta}_G)=
\mathcal{L}_{\mathrm{data}}^{\mathrm{grid}}
(\boldsymbol{\theta}_F,\boldsymbol{\theta}_G)
+ 
\lambda_F \|\boldsymbol{\theta}_F\|_2^2 + \lambda_G \|\boldsymbol{\theta}_G\|_2^2 $.
For each $\lambda_{\mathrm{orth}}>0$, suppose that the penalized objective in \eqref{eq:total_loss} admits a minimizer. Assume that there exists a feasible reference pair $(\boldsymbol{\theta}_F^\dagger,\boldsymbol{\theta}_G^\dagger)=(\tilde{\boldsymbol{\theta}}_F,\boldsymbol{0})$ or $(\boldsymbol{\theta}_F^\dagger,\boldsymbol{\theta}_G^\dagger)=(\boldsymbol{0},\tilde{\boldsymbol{\theta}}_G)$. Such a reference pair satisfies $\mathcal{P}_{\mathrm{orth}}(\boldsymbol{\theta}_F^\dagger,\boldsymbol{\theta}_G^\dagger)=0 $ and $ \mathcal{L}_1(\boldsymbol{\theta}_F^\dagger,\boldsymbol{\theta}_G^\dagger) $ is finite.  Let $C^\dagger
:= \mathcal{L}_1(\boldsymbol{\theta}_F^\dagger,\boldsymbol{\theta}_G^\dagger)$. Since $(\widehat{\boldsymbol{\theta}}_{F},\widehat{\boldsymbol{\theta}}_{G})$ is a minimizer of $\mathcal{L}(\boldsymbol{\theta}_F,\boldsymbol{\theta}_G)$,  we have
\begin{align*}
\mathcal{L}(\widehat{\boldsymbol{\theta}}_{F},\widehat{\boldsymbol{\theta}}_{G})
\le
\mathcal{L}(\boldsymbol{\theta}_F,\boldsymbol{\theta}_G)
\quad
\text{for all feasible } (\boldsymbol{\theta}_F,\boldsymbol{\theta}_G).
\end{align*}

In particular, taking $(\boldsymbol{\theta}_F,\boldsymbol{\theta}_G)=(\boldsymbol{\theta}_F^\dagger,\boldsymbol{\theta}_G^\dagger)$ gives
$
\mathcal{L}(\widehat{\boldsymbol{\theta}}_{F},\widehat{\boldsymbol{\theta}}_{G})
\le
\mathcal{L}(\boldsymbol{\theta}_F^\dagger,\boldsymbol{\theta}_G^\dagger).
$
Expanding both sides, we obtain
$
\mathcal{L}_1(\widehat{\boldsymbol{\theta}}_{F},\widehat{\boldsymbol{\theta}}_{G})
+\lambda_{\mathrm{orth}}\,\mathcal{P}_{\mathrm{orth}}(\widehat{\boldsymbol{\theta}}_{F},\widehat{\boldsymbol{\theta}}_{G})
\le
C^\dagger.
$
Since $\mathcal{L}_1(\widehat{\boldsymbol{\theta}}_{F},\widehat{\boldsymbol{\theta}}_{G})\ge 0$, we have $0 \le \lambda_{\mathrm{orth}}\,\mathcal{P}_{\mathrm{orth}}(\widehat{\boldsymbol{\theta}}_{F},\widehat{\boldsymbol{\theta}}_{G})
\le C^\dagger$. Dividing both sides by $\lambda_\mathrm{orth}>0$ yields
\begin{align*}
0 \le \mathcal{P}_{\mathrm{orth}}(\widehat{\boldsymbol{\theta}}_{F},\widehat{\boldsymbol{\theta}}_{G})
\le
\frac{C^\dagger}{\lambda_\mathrm{orth}}.
\end{align*}
Since $C^\dagger$ does not depend on $\lambda_\mathrm{orth}$, we obtain
\begin{align*}
\frac{C^\dagger}{\lambda_\mathrm{orth}}\to 0
\quad\text{as }\lambda_\mathrm{orth}\to\infty.
\end{align*}
The squeeze theorem implies that
\begin{align*}
\mathcal{P}_{\mathrm{orth}}
(\widehat{\boldsymbol{\theta}}_{F},\widehat{\boldsymbol{\theta}}_{G})
\to 0
\quad
\text{as }
\lambda_{\mathrm{orth}}\to\infty.
\end{align*}
This completes the proof.
\end{proof}

\subsection{Proof of Lemma \ref{lem:lipschitz_squared_loss}}
\begin{proof}
For any forecast time point $t$, we have
\begin{align*} 
\left|
\|Y_t-h_1\|_{L_2(\mathcal U)}^2
-
\|Y_t-h_2\|_{L_2(\mathcal U)}^2
\right| 
&=
\left|
\langle h_2-h_1,\,2Y_t-h_1-h_2\rangle
\right| \\
&\le
\|h_1-h_2\|_{L_2(\mathcal U)}
\,
\|2Y_t-h_1-h_2\|_{L_2(\mathcal U)}.
\end{align*}
By Assumption~\ref{ass:overall_bounded}, we have
$
\|2Y_t-h_1-h_2\|_{L_2(\mathcal U)}
\le
2B_Y+2(B_F+B_G).
$
Let $L_{\mathrm{lips}}:=B_Y+B_F+B_G$. Then
\begin{equation*}
\left|
\|Y_t-h_1\|_{L_2(\mathcal U)}^2
-
\|Y_t-h_2\|_{L_2(\mathcal U)}^2
\right|
\le
2L_{\mathrm{lips}}
\|h_1-h_2\|_{L_2(\mathcal U)}.
\end{equation*}
This completes the proof.
\end{proof}

\subsection{Proof of Lemma \ref{lem:flr_rademacher_complexity}}

\begin{proof}
For any $f_{\boldsymbol{\theta}_F}\in\mathcal F$, under the B-spline basis expansion in Section~\ref{sec:basis}, we write
$
f_{\boldsymbol{\theta}_F}(X_{t-l})
=  \left(\boldsymbol{\mu}+\boldsymbol{B}^{\top}\boldsymbol{d}_{t-l}\right)^{\top}
\boldsymbol{\psi}(u).
$
Therefore,
\begin{align}
\frac{2}{n_{\mathrm{eff}}}
\sum_{t=l+1}^{T}
\xi_t f_{\boldsymbol{\theta}_F}(X_{t-l}) 
&=
\frac{2}{n_{\mathrm{eff}}}
\sum_{t=l+1}^{T}
\xi_t
\left(\boldsymbol{\mu}+\boldsymbol{B}^{\top}\boldsymbol{d}_{t-l}\right)^{\top}\boldsymbol\psi(u) \notag \\
&=
2\left[
\left(
\frac{1}{n_{\mathrm{eff}}}
\sum_{t=l+1}^{T}\xi_t
\right)\boldsymbol{\mu}
+
\boldsymbol{B}^{\top}
\left(
\frac{1}{n_{\mathrm{eff}}}
\sum_{t=l+1}^{T}\xi_t\boldsymbol{d}_{t-l}
\right)
\right]^{\top} \boldsymbol\psi(u),
\label{eq:fof_rad_pf1}
\end{align}
where $\xi_{l+1},\ldots,\xi_T$ are independent Rademacher random variables.
Let
$
\bar\xi
:=
\frac{1}{n_{\mathrm{eff}}}
\sum_{t=l+1}^{T}\xi_t,
$
and 
$
\boldsymbol{v}_{\xi}
:=
\frac{1}{n_{\mathrm{eff}}}
\sum_{t=l+1}^{T}
\xi_t\boldsymbol{d}_{t-l}
$. By independence and the defining properties of Rademacher variables, we have
\begin{align*}
\mathbb E_\xi\bar\xi^2
=
\mathbb E_\xi
\left[
\left(
\frac{1}{n_{\mathrm{eff}}}
\sum_{t=l+1}^{T}\xi_t
\right)^2
\right]  
=
\frac{1}{n_{\mathrm{eff}}^2}
\sum_{t=l+1}^{T}
\sum_{s=l+1}^{T}
\mathbb E_\xi[\xi_t\xi_s]
=
\frac{1}{n_{\mathrm{eff}}},
\end{align*}
\begin{align*}
\mathbb E_\xi\|\boldsymbol{v}_{\xi}\|_2^2
=
\mathbb E_\xi
\left\|
\frac{1}{n_{\mathrm{eff}}}
\sum_{t=l+1}^{T}
\xi_t\boldsymbol{d}_{t-l}
\right\|_2^2  
=
\frac{1}{n_{\mathrm{eff}}^2}
\sum_{t=l+1}^{T}
\sum_{s=l+1}^{T}
\mathbb E_\xi[\xi_t\xi_s]
\left\langle
\boldsymbol{d}_{t-l},
\boldsymbol{d}_{s-l}
\right\rangle
=
\frac{1}{n_{\mathrm{eff}}^2}
\sum_{t=l+1}^{T}
\|\boldsymbol{d}_{t-l}\|_2^2.
\end{align*}
Taking the $L_2(\mathcal U)$ norm on both sides of \eqref{eq:fof_rad_pf1} gives
\begin{align*}
\left\|
\frac{2}{n_{\mathrm{eff}}}
\sum_{t=l+1}^{T}
\xi_t f_{\boldsymbol{\theta}_F}(X_{t-l})
\right\|_{L_2(\mathcal U)}
=
2
\left\|
\left(
\bar\xi\boldsymbol{\mu}+\boldsymbol{B}^{\top} \boldsymbol{v}_{\xi}
\right)^{\top} 
\boldsymbol\psi(u)
\right\|_{L_2(\mathcal U)}.
\end{align*}
Since the response-domain basis $\boldsymbol{\psi}$ is a standard B-spline basis on the bounded domain $\mathcal U=[0,1]$, the partition-of-unity property implies that
$
\int_{\mathcal U}\|\boldsymbol{\psi}(u)\|_2^2\,du \le 1.
$
By the Cauchy--Schwarz inequality,
\begin{align*}
\left\|
\left(
\bar\xi\boldsymbol{\mu}+\boldsymbol{B}^{\top} \boldsymbol{v}_{\xi}
\right)^{\top} 
\boldsymbol\psi(u)
\right\|_{L_2(\mathcal U)}^2 
&=
\int_{\mathcal U}
\left[
\left(
\bar\xi\boldsymbol{\mu}+\boldsymbol{B}^{\top} \boldsymbol{v}_{\xi}
\right)^{\top} 
\boldsymbol\psi(u)
\right]^2
du \notag \\
&\le
\left\|
\bar\xi\boldsymbol{\mu}+\boldsymbol{B}^{\top} \boldsymbol{v}_{\xi}
\right\|_2^2
\int_{\mathcal U}
\|\boldsymbol\psi(u)\|_2^2\,du \notag \\
&\le
\left\|
\bar\xi\boldsymbol{\mu}+\boldsymbol{B}^{\top} \boldsymbol{v}_{\xi}
\right\|^2_2.
\end{align*}
Therefore,
\begin{align*}
\sup_{f_{\boldsymbol{\theta}_F}\in\mathcal F} \left\|
\frac{2}{n_{\mathrm{eff}}}
\sum_{t=l+1}^{T}
\xi_t f_{\boldsymbol{\theta}_F}(X_{t-l})
\right\|_{L_2(\mathcal U)}
&\le
2
\sup_{\boldsymbol{\theta}_F\in\Theta_F}
\left\|
\bar\xi\boldsymbol{\mu}+\boldsymbol{B}^{\top} \boldsymbol{v}_{\xi}
\right\|_2 \notag \\
&\le
2
\sup_{\boldsymbol{\theta}_F\in\Theta_F}
\left(
|\bar\xi|\|\boldsymbol{\mu}\|_2
+
\|\boldsymbol{B}\|_F
\|\boldsymbol{v}_{\xi}\|_2
\right) \notag \\
&\le
2
\sup_{\boldsymbol{\theta}_F\in\Theta_F}
\left(
\bar\xi^2+\|\boldsymbol{v}_{\xi}\|_2^2
\right)^{1/2}
\left(
\|\boldsymbol{\mu}\|_2^2+\|\boldsymbol{B}\|_F^2
\right)^{1/2} \notag \\
&\le
2\sqrt{R_F}
\left(
\bar\xi^2+\|\boldsymbol{v}_{\xi}\|_2^2
\right)^{1/2}.
\end{align*}

Taking expectation with respect to the Rademacher variables and applying Jensen's inequality gives
\begin{align*}
\widehat{\mathfrak R}^{\,\mathrm{abs}}_{n_{\mathrm{eff}}}(\mathcal F)
&\le
2\sqrt{R_F}
\mathbb E_\xi
\left[
\left(
\bar\xi^2+\|\boldsymbol{v}_{\xi}\|_2^2
\right)^{1/2}
\right]   \notag \\
&\le
2\sqrt{R_F}
\left[
\mathbb E_\xi\bar\xi^2
+
\mathbb E_\xi\|\boldsymbol{v}_{\xi}\|_2^2
\right]^{1/2}  \notag \\
&\le
2\sqrt{R_F}
\left[
\frac{1}{n_{\mathrm{eff}}}
+
\frac{1}{n_{\mathrm{eff}}^2}
\sum_{t=l+1}^{T}
\|\boldsymbol{d}_{t-l}\|_2^2
\right]^{1/2} \notag \\
&\le
2
\sqrt{
\frac{R_F(1+C_d^2)}{n_{\mathrm{eff}}}
}.
\end{align*}
This completes the proof.
\end{proof}

\subsection{Proof of Lemma \ref{lem:gcn_rademacher_bound}}

\begin{proof}
The proof adapts the Rademacher complexity argument for one-hidden-layer GCNs developed by \citet{lv2021generalization} to the regression GCN considered here. Compared with Theorem~1 of \citet{lv2021generalization}, our setting differs in several respects. First, the empirical process is indexed by the available forecast time points $t=l+1,\ldots,T$ for a fixed target node $i$, while the graph filter $\boldsymbol{\bar A}$ is fixed and shared across time. Second, the GCN produces a vector-valued output on the common observation grid, the target-node row of $\boldsymbol{H}_{t-l}^{(0,i)}$ is set to zero, and the output layer is linear. Finally, Assumption~\ref{ass:gcn_neighbor_bound} requires only a uniform upper bound on the neighborhood size rather than an exactly common degree across nodes. These differences are handled explicitly below when adapting the scalar-output bound to our function-valued forecasting setting.

By Definition~\ref{def:abs_rade_com}, the absolute empirical Rademacher complexity of the GCN class is 
\begin{equation*}
\widehat{\mathfrak{R}}_{n_{\mathrm{eff}}}^{\mathrm{abs}}(\mathcal{G})
=
\mathbb{E}_{\xi}
\left[
\sup_{   g_{\boldsymbol{\theta}_G} \in \mathcal{G}}
\left\|
\frac{2}{n_{\mathrm{eff}}}
\sum_{t=l+1}^{T}
\xi_t
g_{\boldsymbol{\theta}_G}
\bigl(
\boldsymbol{X}_{-i,t-l};\boldsymbol{A}
\bigr)
\right\|_{L_2(\mathcal{U})}
\right],
\end{equation*}
where $\xi_{l+1},\ldots,\xi_T$ are independent Rademacher variables. As defined in Section~\ref{sec:basis}, the graph component is evaluated on the common observation grid $u_1,\ldots,u_p$, with
\begin{equation*}
\left[
f_{\mathrm{GCN}}
\left(
\boldsymbol H_{t-l}^{(0,i)},\boldsymbol{A}
\right)
\right]_{i,:}
=
\bigl(
G_{i,t}(u_1),\ldots,G_{i,t}(u_p)
\bigr)
=
\left[
\boldsymbol{\bar{ A}}
\sigma\left(
\boldsymbol{\bar{ A}}
\boldsymbol H_{t-l}^{(0,i)}
\boldsymbol{W}_G^{(1)}
\right)
\boldsymbol{W}_G^{(2)}
\right]_{i,:}.
\end{equation*}

Let $ \mathcal I_p:\mathbb R^p\rightarrow L_2(\mathcal U) $ denote the linear reconstruction operator associated with the common observation grid, so that
$
G_{i,t}(\cdot)
=
\mathcal I_p
\left(
G_{i,t}(u_1),\ldots,G_{i,t}(u_p)
\right).
$
Assume that $\mathcal I_p$ is bounded; that is, there exists a constant
$C_{\mathcal I}>0$ such that
\begin{equation*}
\left\|
\mathcal I_p(\boldsymbol z)
\right\|_{L_2(\mathcal U)}
\le
C_{\mathcal I}
\|\boldsymbol z\|_2,
\qquad
\boldsymbol z\in\mathbb R^p.
\end{equation*}
Since $\mathcal I_p$ is linear,
\begin{equation*}
\begin{aligned}
\widehat{\mathfrak R}_{n_{\mathrm{eff}}}^{\mathrm{abs}}(\mathcal G)
&=
\mathbb E_{\xi}
\left[
\sup_{\boldsymbol{\theta}_G\in\Theta_G}
\left\|
\mathcal I_p
\left\{
\frac{2}{n_{\mathrm{eff}}}
\sum_{t=l+1}^{T}
\xi_t
\left[
\boldsymbol{\bar A}
\sigma\left(
\boldsymbol{\bar A}
\boldsymbol H_{t-l}^{(0,i)}
 \boldsymbol{W}_G^{(1)}
\right)
 \boldsymbol{W}_G^{(2)}
\right]_{i,:}
\right\}
\right\|_{L_2(\mathcal U)}
\right]
\\
&\le
C_{\mathcal I}
\mathbb E_{\xi}
\left[
\sup_{\boldsymbol{\theta}_G\in\Theta_G}
\left\|
\frac{2}{n_{\mathrm{eff}}}
\sum_{t=l+1}^{T}
\xi_t
\left[
\boldsymbol{\bar A}
\sigma\left(
\boldsymbol{\bar A}
\boldsymbol H_{t-l}^{(0,i)}
\boldsymbol{W}_G^{(1)}
\right)
\boldsymbol{W}_G^{(2)}
\right]_{i,:}
\right\|_2
\right].
\end{aligned}
\end{equation*}
Therefore, it remains to control the corresponding finite-dimensional quantity. Unlike the one-hidden-layer GCN considered in \citet{lv2021generalization}, which applies an activation function at the scalar output, our GCN uses a linear output layer. Consequently, the final-layer weight matrix $\boldsymbol{W}_G^{(2)}$ can be factored out of the Rademacher sum and controlled directly by its Frobenius norm. Specifically,
\begin{align*}
\left\|
\sum_{t=l+1}^{T}
\xi_t
\left[
\boldsymbol{\bar A}
\sigma\!\left(
\boldsymbol{\bar A} \boldsymbol{H}_{t-l}^{(0,i)} \boldsymbol{W}_G^{(1)}
\right)
\boldsymbol{W}_G^{(2)}
\right]_{i,:}
\right\|_2
& =
\left\|
\left\{
\sum_{t=l+1}^{T}
\xi_t
\left[
\boldsymbol{\bar A}
\sigma\!\left(
\boldsymbol{\bar A} 
\boldsymbol{H}_{t-l}^{(0,i)} \boldsymbol{W}_G^{(1)}
\right)
\right]_{i,:}
\right\}
\boldsymbol{W}_G^{(2)}
\right\|_2 \\
&\le
\left\|
\sum_{t=l+1}^{T}
\xi_t
\left[
\boldsymbol{\bar A}
\sigma\!\left(
\boldsymbol{\bar A} \boldsymbol{H}_{t-l}^{(0,i)} \boldsymbol{W}_G^{(1)}
\right)
\right]_{i,:}
\right\|_2
\left\|\boldsymbol{W}_G^{(2)}\right\|_F.
\end{align*}
Assumption~\ref{ass:gcn_params_bound} implies
$
\|\boldsymbol{W}_G^{(1)}\|_F
\le \sqrt{R_G}
$
and  
$
\|\boldsymbol{W}_G^{(2)}\|_F
\le \sqrt{R_G}.
$
By the Cauchy--Schwarz inequality, it follows that
\begin{align}
\widehat{\mathfrak R}^{\mathrm{abs}}_{n_{\mathrm{eff}}}(\mathcal G)
\le
\frac{2 C_{\mathcal I} \sqrt{R_G}}{n_{\mathrm{eff}}}
\mathbb E_{\xi}
\left[
\sup_{\|\boldsymbol{W}_G^{(1)}\|_F\le\sqrt{R_G}}
\left\|
\sum_{t=l+1}^{T}
\xi_t
\left[
\boldsymbol{\bar A}
\sigma\!\left(
\boldsymbol{\bar A} \boldsymbol{H}_{t-l}^{(0,i)} \boldsymbol{W}_G^{(1)}
\right)
\right]_{i,:}
\right\|_2
\right].
\label{eq:rade_G1}
\end{align}

To control the remaining term, we consider the hidden coordinates separately. Write
$
\boldsymbol{W}_G^{(1)}
=
\bigl(
\boldsymbol w_1,\ldots,\boldsymbol w_{d_h}
\bigr),
$
where $\boldsymbol w_k\in\mathbb R^p$ denotes the $k$th column of
$\boldsymbol{W}_G^{(1)}$. For every hidden coordinate $k$,

\begin{equation*}
\begin{aligned}
\left[
\boldsymbol{\bar A}
\sigma\left(
\boldsymbol{\bar A} \boldsymbol{H}_{t-l}^{(0,i)}   \boldsymbol{W}_G^{(1)}
\right)
\right]_{i,k}
&=
\sum_{j=1}^{N}
\bar A_{ij}
\sigma\left(
\sum_{m=1}^{N}
\bar A_{jm}
\left\langle
\boldsymbol{H}_{t-l,m,:}^{(0,i)},
\boldsymbol w_k
\right\rangle
\right).
\end{aligned}
\end{equation*}
By Assumption~\ref{ass:gcn_neighbor_bound}, each node has at most $q$ neighbors, including the self-loop. Thus, each row of $\boldsymbol{\bar A}$ also contains at most $q$ nonzero entries. If $\boldsymbol w_k=\boldsymbol 0$, the corresponding hidden coordinate is zero and can be omitted. If $\boldsymbol w_k\neq\boldsymbol 0$, the positive homogeneity of ReLU gives
\begin{equation*}
\begin{aligned}
&
\sigma\left(
\sum_{m=1}^{N}
\bar A_{jm}
\left\langle
\boldsymbol{H}_{t-l,m,:}^{(0,i)},
\boldsymbol w_k
\right\rangle
\right)
\\
&\qquad=
\|\boldsymbol w_k\|_2
\sigma\left(
\sum_{m=1}^{N}
\bar A_{jm}
\left\langle
\boldsymbol{H}_{t-l,m,:}^{(0,i)},
\frac{\boldsymbol w_k}{\|\boldsymbol w_k\|_2}
\right\rangle
\right).
\end{aligned}
\end{equation*}
Consequently,
\begin{align}
\left\|
\sum_{t=l+1}^{T}
\xi_t
\left[
\boldsymbol{\bar A}
\sigma\left(
\boldsymbol{\bar A} \boldsymbol{H}_{t-l}^{(0,i)}\boldsymbol{W}_G^{(1)}
\right)
\right]_{i,:}
\right\|_2^2    \notag
&=
\sum_{k=1}^{d_h}
\|\boldsymbol w_k\|_2^2
\left|
\sum_{t=l+1}^{T}
\xi_t
\sum_{j=1}^{N}
\bar A_{ij}
\sigma\left(
\sum_{m=1}^{N}
\bar A_{jm}
\left\langle
\boldsymbol{H}_{t-l,m,:}^{(0,i)},
\frac{\boldsymbol w_k}{\|\boldsymbol w_k\|_2}
\right\rangle
\right)
\right|^2   \\ \notag
&\le
\|\boldsymbol{W}_G^{(1)}\|_F^2
\sup_{\|\boldsymbol v\|_2\le 1}
\left|
\sum_{t=l+1}^{T}
\xi_t
\sum_{j=1}^{N}
\bar A_{ij}
\sigma\left(
\sum_{m=1}^{N}
\bar A_{jm}
\left\langle
\boldsymbol{H}_{t-l,m,:}^{(0,i)},
\boldsymbol v
\right\rangle
\right)
\right|^2    \\
&\le
R_G
\sup_{\|\boldsymbol v\|_2\le 1}
\left|
\sum_{t=l+1}^{T}
\xi_t
\sum_{j=1}^{N}
\bar A_{ij}
\sigma\left(
\sum_{m=1}^{N}
\bar A_{jm}
\left\langle
\boldsymbol{H}_{t-l,m,:}^{(0,i)},
\boldsymbol v
\right\rangle
\right)
\right|^2
\label{eq:rade_G2}
\end{align}
Combining~(\ref{eq:rade_G1}) and~(\ref{eq:rade_G2}), we obtain
\begin{align*}
\widehat{\mathfrak R}^{\mathrm{abs}}_{n_{\mathrm{eff}}}(\mathcal G)
&\le
\frac{2 C_{\mathcal I} \sqrt{R_G}}{n_{\mathrm{eff}}}
\mathbb E_{\xi}
\left[
\sqrt{R_G}
\sup_{\|\boldsymbol v\|_2\le 1}
\left|
\sum_{t=l+1}^{T}
\xi_t
\sum_{j=1}^{N}
\bar A_{ij}
\sigma\left(
\sum_{m=1}^{N}
\bar A_{jm}
\left\langle
\boldsymbol{H}_{t-l,m,:}^{(0,i)},
\boldsymbol v
\right\rangle
\right)
\right|
\right] \\
&=
\frac{2 C_{\mathcal I} R_G}{n_{\mathrm{eff}}}
\mathbb E_{\xi}
\left[
\sup_{\|\boldsymbol v\|_2\le 1}
\left|
\sum_{t=l+1}^{T}
\xi_t
\sum_{j=1}^{N}
\bar A_{ij}
\sigma\left(
\sum_{m=1}^{N}
\bar A_{jm}
\left\langle
\boldsymbol{H}_{t-l,m,:}^{(0,i)},
\boldsymbol v
\right\rangle
\right)
\right|
\right] 
\end{align*}

Since $\boldsymbol{\bar A}$ is fixed across the forecast time points, the triangle inequality and the Ledoux--Talagrand contraction inequality yield
\begin{align}
\widehat{\mathfrak R}_{n_{\mathrm{eff}}}^{\mathrm{abs}}(\mathcal G)
&\le
\frac{2C_{\mathcal I}R_G}{n_{\mathrm{eff}}}
\sum_{j=1}^{N}
|\bar A_{ij}|
\,
\mathbb E_{\xi}
\left[
\sup_{\|\boldsymbol v\|_2\le1}
\left|
\sum_{t=l+1}^{T}
\xi_t
\sigma\left(
\sum_{m=1}^{N}
\bar A_{jm}
\left\langle
\boldsymbol{H}_{t-l,m,:}^{(0,i)}, \boldsymbol v
\right\rangle
\right)
\right|
\right] \notag
\\
&\le
\frac{4C_{\mathcal I}R_G}{n_{\mathrm{eff}}}
\sum_{j=1}^{N}
|\bar A_{ij}|
\,
\mathbb E_{\xi}
\left[
\sup_{\|\boldsymbol v\|_2\le1}
\left|
\sum_{t=l+1}^{T}
\xi_t
\sum_{m=1}^{N}
\bar A_{jm}
\left\langle
\boldsymbol{H}_{t-l,m,:}^{(0,i)}, \boldsymbol v
\right\rangle
\right|
\right].
\label{eq:rade_G3}
\end{align}
By the dual representation of the Euclidean norm, for any $\boldsymbol z\in\mathbb R^p$, $\| \boldsymbol z \|_2 = \sup_{\| \boldsymbol v \|_2 \le 1} \left| \left\langle \boldsymbol{z}, \boldsymbol{v} \right\rangle \right|$. Therefore, 

\begin{align*}
\sup_{\|\boldsymbol{v}\|_2\le1}
\left|
\sum_{t=l+1}^{T}
\xi_t
\sum_{m=1}^{N}
\bar A_{jm}
\left\langle
\boldsymbol{H}_{t-l,m,:}^{(0,i)},\boldsymbol{v}
\right\rangle
\right|
&=
\sup_{\|\boldsymbol{v}\|_2\le1}
\left|
\left\langle
\sum\limits_{t=l+1}^{T}
\xi_t
\sum\limits_{m=1}^{N}
\bar A_{jm}
\boldsymbol{H}_{t-l,m,:}^{(0,i)}, \boldsymbol{v}
\right\rangle
\right|   \\
&=
\left\|
\sum_{t=l+1}^{T}
\xi_t
\sum_{m=1}^{N}
\bar A_{jm}
\boldsymbol{H}_{t-l,m,:}^{(0,i)}
\right\|_2.
\end{align*}
Substituting back into~\eqref{eq:rade_G3} and applying Jensen's inequality gives
\begin{align}
\widehat{\mathfrak R}_{n_{\mathrm{eff}}}^{\mathrm{abs}}(\mathcal G)
&\le
\frac{4C_{\mathcal I}R_G}{n_{\mathrm{eff}}}
\sum_{j=1}^{N}
|\bar A_{ij}|  \,
\mathbb E_\xi
\left\|
\sum_{t=l+1}^{T}
\xi_t
\sum_{m=1}^{N}
\bar A_{jm}
\boldsymbol{H}_{t-l,m,:}^{(0,i)}
\right\|_2  \notag
\\
&\le
\frac{4C_{\mathcal I}R_G}{n_{\mathrm{eff}}}
\sum_{j=1}^{N}
|\bar A_{ij}|
\left\{
\mathbb E_\xi
\left\|
\sum_{t=l+1}^{T}
\xi_t
\sum_{m=1}^{N}
\bar A_{jm}
\boldsymbol{H}_{t-l,m,:}^{(0,i)}
\right\|_2^2
\right\}^{1/2}  \notag
\\
&=
\frac{4C_{\mathcal I}R_G}{n_{\mathrm{eff}}}
\sum_{j=1}^{N}
|\bar A_{ij}|
\left\{
\sum_{t=l+1}^{T}
\left\|
\sum_{m=1}^{N}
\bar A_{jm}
\boldsymbol{H}_{t-l,m,:}^{(0,i)}
\right\|_2^2
\right\}^{1/2},
\label{eq:rade_G4}
\end{align}
where the last equality follows from the independence of the Rademacher variables, with $\mathbb E_\xi(\xi_t\xi_s)=1$ when $t=s$ and $\mathbb E_\xi(\xi_t\xi_s)=0$ otherwise.

By the definition of
$
\boldsymbol{H}_{t-l}^{(0,i)}
$
and the boundedness of the input vectors, each row satisfies 
$
\left\|
\boldsymbol H_{t-l, j,:}^{(0,i)}
\right\|_2
\le B_X
$ for every node $j$ and forecast time point $t$. In particular, the zero row corresponding to the target node automatically satisfies the same bound. Next, by the Cauchy--Schwarz inequality,
\begin{equation*}
\begin{aligned}
\left\|
\sum_{m=1}^{N}
\bar A_{jm}
\boldsymbol{H}_{t-l,m,:}^{(0,i)}
\right\|_2
&\le
\left(
\sum_{m:\,\bar A_{jm}\neq0}
\bar A_{jm}^{\,2}
\right)^{1/2}
\left(
\sum_{m:\,\bar A_{jm}\neq0}
\left\|
\boldsymbol{H}_{t-l,m,:}^{(0,i)}
\right\|_2^2
\right)^{1/2} \\
&\le
\left\| \boldsymbol{\bar A}_{j,:} \right\|_2 \sqrt{q} B_X \\
&\le
\left\| \boldsymbol{\bar A} \right\|_2 \sqrt{q} B_X \\
&\le
\sqrt{q} \Lambda_S \,B_X.
\end{aligned}
\end{equation*}
Substituting this bound into~\eqref{eq:rade_G4} yields
\begin{equation*}
\begin{aligned}
\widehat{\mathfrak R}_{n_{\mathrm{eff}}}^{\mathrm{abs}}(\mathcal G)
&\le
\frac{4C_{\mathcal I}R_G}{n_{\mathrm{eff}}}
\sum_{j=1}^{N}
|\bar A_{ij}|
\,
\left\{
n_{\mathrm{eff}} q  \Lambda_S^2 B_X^2
\right\}^{1/2},
\\
&=
\frac{
4C_{\mathcal I}R_G\Lambda_S B_X\sqrt q 
}{
\sqrt{n_{\mathrm{eff}}}
}
\sum_{j=1}^{N}
|\bar A_{ij}|.
\end{aligned}
\end{equation*}
Finally, since the $i$-th row of $\boldsymbol{\bar A}$ has at most $q$ nonzero entries,
$
\sum_{j=1}^{N}
|\bar A_{ij}|
\le
q\max_{r,s}|\bar A_{rs}|.
$
Therefore,
\begin{equation*}
\widehat{\mathfrak R}_{n_{\mathrm{eff}}}^{\mathrm{abs}}(\mathcal G)
\le
\frac{
4C_{\mathcal I}R_G\Lambda_S B_X
q^{3/2}
\max_{r,s}|\bar A_{rs}|
}{
\sqrt{n_{\mathrm{eff}}}
}.
\end{equation*}

\end{proof}

\subsection{Proof of Theorem \ref{thm:estimation_error}}

\begin{proof}
By the optimality of $\widehat{\boldsymbol{\theta}}$, we have
\begin{align}
\mathcal L^p(\widehat{\boldsymbol{\theta}})-\mathcal L^p(\boldsymbol{\theta}^*)
&=
\bigl\{\mathcal L^p(\widehat{\boldsymbol{\theta}})-\mathcal L(\widehat{\boldsymbol{\theta}})\bigr\}
+
\bigl\{\mathcal L(\widehat{\boldsymbol{\theta}})-\mathcal L(\boldsymbol{\theta}^*)\bigr\}
+
\bigl\{\mathcal L(\boldsymbol{\theta}^*)-\mathcal L^p(\boldsymbol{\theta}^*)\bigr\} \notag\\
&\le
\bigl|\mathcal L^p(\widehat{\boldsymbol{\theta}})-\mathcal L(\widehat{\boldsymbol{\theta}})\bigr|
+
\bigl|\mathcal L(\boldsymbol{\theta}^*)-\mathcal L^p(\boldsymbol{\theta}^*)\bigr| \notag\\
&\le
2\sup_{\boldsymbol{\theta}_F,\boldsymbol{\theta}_G}
\left|
\mathcal L(\boldsymbol{\theta}_F,\boldsymbol{\theta}_G)
-
\mathcal L^p(\boldsymbol{\theta}_F,\boldsymbol{\theta}_G)
\right| \notag\\
&=
2\sup_{\boldsymbol{\theta}_F,\boldsymbol{\theta}_G}
\left|
\widehat{\mathcal R}(\boldsymbol{\theta}_F,\boldsymbol{\theta}_G)
-
\mathcal R(\boldsymbol{\theta}_F,\boldsymbol{\theta}_G)
\right|.
\label{eq:basic_oracle_ineq1}
\end{align}

Since each parameter pair $(\boldsymbol{\theta}_F,\boldsymbol{\theta}_G)$ induces a loss function
$\ell_{\boldsymbol{\theta}_F,\boldsymbol{\theta}_G}\in\mathcal H^{\mathrm{loss}}$, we define
$
\Delta
:=
\sup_{\ell\in\mathcal H^{\mathrm{loss}}}
\left|
\widehat R(\ell)
-
R(\ell)
\right|,
$
with
$
\widehat R(\ell)
:=
\frac{1}{n_{\mathrm{eff}}}
\sum_{t=l+1}^{T}
\ell(\boldsymbol{Z}_t)
$
and 
$
R(\ell)
:=
\mathbb E[\widehat R(\ell)].
$
The oracle inequality (\ref{eq:basic_oracle_ineq1}) can be rewritten as
\begin{align}
\mathcal L^p(\widehat{\boldsymbol{\theta}})-\mathcal L^p(\boldsymbol{\theta}^*)
\le
2\Delta.
\label{eq:basic_oracle_ineq2}
\end{align}

To bound the uniform deviation $\Delta$, define the symmetrized loss class
$
\widetilde{\mathcal H}^{\mathrm{loss}}
:=
\mathcal H^{\mathrm{loss}}\cup(-\mathcal H^{\mathrm{loss}}).
$
Then
$
\Delta
=
\sup_{\ell\in\mathcal H^{\mathrm{loss}}}
\left|
\widehat R(\ell)-R(\ell)
\right|
=
\sup_{g\in\widetilde{\mathcal H}^{\mathrm{loss}}}
\left\{
R(g)-\widehat R(g)
\right\}.
$
Thus, the two-sided deviation over $\mathcal H^{\mathrm{loss}}$ is equivalent to a one-sided deviation over the symmetrized loss class $\widetilde{\mathcal H}^{\mathrm{loss}}$. Under Assumption~\ref{ass:overall_bounded}, for any 
$\ell_{\boldsymbol{\theta}_F,\boldsymbol{\theta}_G}\in\mathcal H^{\mathrm{loss}}$, by the triangle inequality,
\begin{equation*}
\ell_{\boldsymbol{\theta}_F,\boldsymbol{\theta}_G}(\boldsymbol{Z}_t)
\le
\left(
\|Y_t\|_{L_2(\mathcal U)}
+
\|f_{\boldsymbol{\theta}_F}(X_{t-l})\|_{L_2(\mathcal U)}
+
\|g_{\boldsymbol{\theta}_G}(\boldsymbol{X}_{-i,t-l};\boldsymbol{A})\|_{L_2(\mathcal U)}
\right)^2
\le
(B_Y+B_F+B_G)^2.
\end{equation*}
Recall from Lemma~\ref{lem:lipschitz_squared_loss} that
$
L_{\mathrm{lips}}=B_Y+B_F+B_G,
$
and hence
$
\sup_{g\in\widetilde{\mathcal H}^{\mathrm{loss}}}
\|g\|_{\infty}
\le
L^2_{\mathrm{lips}}
<
\infty.
$
By Corollary 12 of~\citet{mcdonald2011rademacher}, with probability at least $1-\delta$, the following inequality holds simultaneously for all $g\in\widetilde{\mathcal H}^{\mathrm{loss}}$, 
\begin{equation*}
R(g)-\widehat R(g)
\le
\widehat{\mathfrak R}_{n_{\mathrm{eff}}}
(\widetilde{\mathcal H}^{\mathrm{loss}})
+
36L^2_{\mathrm{lips}}
\sqrt{
\frac{2\log(2/\delta)}
{n_{\mathrm{eff}}}
}.
\end{equation*}
Taking the supremum over $g\in\widetilde{\mathcal H}^{\mathrm{loss}}$, we obtain
\begin{equation}
\Delta
\le
\widehat{\mathfrak R}_{n_{\mathrm{eff}}}
(\widetilde{\mathcal H}^{\mathrm{loss}})
+
36L^2_{\mathrm{lips}}
\sqrt{
\frac{2\log(2/\delta)}
{n_{\mathrm{eff}}}
}.
\label{eq:basic_oracle_ineq3}
\end{equation}
By the definition of the symmetrized loss class,
$
\widetilde{\mathcal H}^{\mathrm{loss}}
=
\mathcal H^{\mathrm{loss}}\cup(-\mathcal H^{\mathrm{loss}}),
$
we have
\begin{align}
\widehat{\mathfrak R}_{n_{\mathrm{eff}}}
(\widetilde{\mathcal H}^{\mathrm{loss}})
&=
\mathbb E_{\xi}
\left[
\sup_{g\in\widetilde{\mathcal H}^{\mathrm{loss}}}
\frac{2}{n_{\mathrm{eff}}}
\sum_{t=l+1}^{T}
\xi_t g(\boldsymbol{Z}_t)
\right] \notag\\
&=
\mathbb E_{\xi}
\left[
\sup_{\ell\in\mathcal H^{\mathrm{loss}}}
\left|
\frac{2}{n_{\mathrm{eff}}}
\sum_{t=l+1}^{T}
\xi_t \ell(\boldsymbol{Z}_t)
\right|
\right] \notag\\
&=
\widehat{\mathfrak R}^{\mathrm{abs}}_{n_{\mathrm{eff}}}
(\mathcal H^{\mathrm{loss}}),
\label{eq:symmetrized_abs_rademacher}
\end{align}
where the last equality follows from Definition~\ref{def:abs_rade_com}.  Therefore, combining \eqref{eq:basic_oracle_ineq2}, \eqref{eq:basic_oracle_ineq3}, and \eqref{eq:symmetrized_abs_rademacher}, we obtain, with probability at least $1-\delta$,
\begin{equation}
\mathcal L^p(\widehat{\boldsymbol{\theta}})-\mathcal L^p(\boldsymbol{\theta}^*)
\le
2\widehat{\mathfrak R}^{\,\mathrm{abs}}_{n_{\mathrm{eff}}}
(\mathcal H^{\mathrm{loss}})
+
72L^2_{\mathrm{lips}}
\sqrt{
\frac{2\log(2/\delta)}
{n_{\mathrm{eff}}}
}.
\label{eq:delta_bound}
\end{equation}

By Lemma~\ref{lem:lipschitz_squared_loss}, the squared loss is Lipschitz on the bounded predictor class with Lipschitz constant
$
2L_{\mathrm{lips}}.
$
Applying the Ledoux--Talagrand contraction inequality~\citep{ledoux1991probability} to the corresponding Rademacher complexities gives
\begin{equation*}
\widehat{\mathfrak R}^{\,\mathrm{abs}}_{n_{\mathrm{eff}}}
(\mathcal H^{\mathrm{loss}})
\le
2L_{\mathrm{lips}}\,
\widehat{\mathfrak R}^{\,\mathrm{abs}}_{n_{\mathrm{eff}}}
(\mathcal H^{\mathrm{pred}}).
\end{equation*}
Since $\mathcal H^{\mathrm{pred}}=\mathcal F+\mathcal G$, the subadditivity of Rademacher complexity gives
\begin{equation*}
\widehat{\mathfrak R}^{\,\mathrm{abs}}_{n_{\mathrm{eff}}}
(\mathcal H^{\mathrm{pred}})
\le
\widehat{\mathfrak R}^{\,\mathrm{abs}}_{n_{\mathrm{eff}}}
(\mathcal F)
+
\widehat{\mathfrak R}^{\,\mathrm{abs}}_{n_{\mathrm{eff}}}
(\mathcal G).
\end{equation*}
Consequently,
\begin{equation*}
\widehat{\mathfrak R}^{\,\mathrm{abs}}_{n_{\mathrm{eff}}}
(\mathcal H^{\mathrm{loss}})
\le
2L_{\mathrm{lips}}
\left\{
\widehat{\mathfrak R}^{\,\mathrm{abs}}_{n_{\mathrm{eff}}}
(\mathcal F)
+
\widehat{\mathfrak R}^{\,\mathrm{abs}}_{n_{\mathrm{eff}}}
(\mathcal G)
\right\}.
\end{equation*}
Then, the bound in \eqref{eq:delta_bound} can be decomposed into two Rademacher complexity terms,
\begin{equation*}
\mathcal L^p(\widehat{\boldsymbol{\theta}})-\mathcal L^p(\boldsymbol{\theta}^*)
\le
4L_{\mathrm{lips}}
\left\{
\widehat{\mathfrak R}^{\,\mathrm{abs}}_{n_{\mathrm{eff}}}(\mathcal F)
+
\widehat{\mathfrak R}^{\,\mathrm{abs}}_{n_{\mathrm{eff}}}(\mathcal G)
\right\}
+
72L^2_{\mathrm{lips}}
\sqrt{
\frac{2\log(2/\delta)}
{n_{\mathrm{eff}}}
}.
\end{equation*}
Plugging in the results from Lemma~\ref{lem:flr_rademacher_complexity} and Lemma~\ref{lem:gcn_rademacher_bound}, we obtain, for a fixed grid resolution $p$,
\begin{equation*}
\begin{aligned}
\mathcal L^p(\widehat{\boldsymbol{\theta}})-\mathcal L^p(\boldsymbol{\theta}^*)
\le
\frac{1}{\sqrt{n_{\mathrm{eff}}}}
\Bigg[
&
8L_{\mathrm{lips}}
\sqrt{R_F(1+C_d^2)}
+
16 C_{\mathcal I} L_{\mathrm{lips}}
q^{3/2} B_X R_G \Lambda_S
\max_{r, s}|\bar A_{rs}|
\\
&+
72L_{\mathrm{lips}}^2
\sqrt{2\log(2/\delta)}
\Bigg].
\end{aligned}
\end{equation*}
This completes the proof.

\end{proof}

\section{Simulation Results}\label{sec:supp_simulation}

Tables~\ref{tab:sim_dense_setting1}--\ref{tab:sim_sparse_setting8} summarize the numerical results for Settings 1--8 at lags $l=1,3,5,10$. Recall that Settings 1--4 correspond to the dense-network regime with $p_{\mathrm{edge}}=0.5$, whereas Settings 5--8 correspond to the sparse-network regime with $p_{\mathrm{edge}}=0.1$. For each method, setting, and lag, we report the mean and median test MAFE and MSFE across 100 Monte Carlo replications, each with a pseudo-random seed.

\begin{table}[!htbp]
\centering
\caption{Test forecasting performance for Setting 1 with $p_{\mathrm{edge}}=0.5$, $N=50$, and $T=50$.}
\label{tab:sim_dense_setting1}
\renewcommand{\arraystretch}{0.72}
\setlength{\tabcolsep}{26pt}
\small
\begin{tabular}{@{}llcccc@{}}
\toprule
& & \multicolumn{2}{c}{\textbf{MAFE}}
& \multicolumn{2}{c}{\textbf{MSFE}} \\
\cmidrule(lr){3-4}\cmidrule(lr){5-6}
Lag  & Method & Mean & Median & Mean & Median \\
\midrule
\multirow{6}{*}{$1$}
& GTFAM    & 0.1682 & 0.1686 & 0.0445 & 0.0445 \\
& GCN      & 0.1688 & 0.1692 & 0.0448 & 0.0448 \\
& FLR      & 0.1826 & 0.1831 & 0.0523 & 0.0525 \\
& UFTS     & 0.1723 & 0.1686 & 0.0481 & 0.0448 \\
& HDFPCA   & 0.1737 & 0.1691 & 0.0481 & 0.0453 \\
& HDFFM    & 0.1709 & 0.1709 & 0.0459 & 0.0461 \\
\addlinespace
\multirow{6}{*}{$3$}
& GTFAM    & 0.1690 & 0.1692 & 0.0448 & 0.0450 \\
& GCN      & 0.1696 & 0.1695 & 0.0451 & 0.0449 \\
& FLR      & 0.1832 & 0.1829 & 0.0526 & 0.0523 \\
& UFTS     & 0.1725 & 0.1686 & 0.0478 & 0.0448 \\
& HDFPCA   & 0.1722 & 0.1703 & 0.0468 & 0.0454 \\
& HDFFM    & 0.1728 & 0.1707 & 0.0473 & 0.0461 \\
\addlinespace
\multirow{6}{*}{$5$}
& GTFAM    & 0.1690 & 0.1687 & 0.0449 & 0.0446 \\
& GCN      & 0.1700 & 0.1706 & 0.0454 & 0.0457 \\
& FLR      & 0.1834 & 0.1836 & 0.0527 & 0.0525 \\
& UFTS     & 0.1702 & 0.1699 & 0.0455 & 0.0453 \\
& HDFPCA   & 0.1731 & 0.1717 & 0.0472 & 0.0464 \\
& HDFFM    & 0.1718 & 0.1715 & 0.0464 & 0.0465 \\
\addlinespace
\multirow{6}{*}{$10$}
& GTFAM    & 0.1683 & 0.1676 & 0.0447 & 0.0449 \\
& GCN      & 0.1689 & 0.1678 & 0.0450 & 0.0447 \\
& FLR      & 0.1824 & 0.1818 & 0.0522 & 0.0523 \\
& UFTS     & 0.1707 & 0.1681 & 0.0461 & 0.0447 \\
& HDFPCA   & 0.1723 & 0.1703 & 0.0469 & 0.0463 \\
& HDFFM    & 0.1719 & 0.1718 & 0.0466 & 0.0463 \\
\bottomrule
\end{tabular}
\end{table}

\begin{table}[!htb]
\centering
\caption{Test forecasting performance for Setting 2 with $p_{\mathrm{edge}}=0.5$, $N=50$, and $T=100$.}
\label{tab:sim_dense_setting2}
\renewcommand{\arraystretch}{0.72}
\setlength{\tabcolsep}{26pt}
\small
\begin{tabular}{@{}llcccc@{}}
\toprule
& & \multicolumn{2}{c}{\textbf{MAFE}}
& \multicolumn{2}{c}{\textbf{MSFE}} \\
\cmidrule(lr){3-4}\cmidrule(lr){5-6}
Lag  & Method & Mean & Median & Mean & Median \\
\midrule
\multirow{6}{*}{$1$}
& GTFAM    & 0.1648 & 0.1650 & 0.0427 & 0.0429 \\
& GCN      & 0.1661 & 0.1661 & 0.0434 & 0.0434 \\
& FLR      & 0.1791 & 0.1792 & 0.0504 & 0.0504 \\
& UFTS     & 0.1667 & 0.1666 & 0.0437 & 0.0435 \\
& HDFPCA   & 0.1663 & 0.1665 & 0.0435 & 0.0434 \\
& HDFFM    & 0.1692 & 0.1690 & 0.0451 & 0.0453 \\
\addlinespace
\multirow{6}{*}{$3$}
& GTFAM    & 0.1651 & 0.1653 & 0.0429 & 0.0428 \\
& GCN      & 0.1661 & 0.1661 & 0.0434 & 0.0432 \\
& FLR      & 0.1793 & 0.1792 & 0.0506 & 0.0504 \\
& UFTS     & 0.1667 & 0.1666 & 0.0438 & 0.0434 \\
& HDFPCA   & 0.1662 & 0.1663 & 0.0435 & 0.0434 \\
& HDFFM    & 0.1692 & 0.1687 & 0.0452 & 0.0451 \\
\addlinespace
\multirow{6}{*}{$5$}
& GTFAM    & 0.1651 & 0.1654 & 0.0429 & 0.0428 \\
& GCN      & 0.1661 & 0.1663 & 0.0434 & 0.0435 \\
& FLR      & 0.1793 & 0.1785 & 0.0505 & 0.0503 \\
& UFTS     & 0.1663 & 0.1664 & 0.0435 & 0.0435 \\
& HDFPCA   & 0.1664 & 0.1663 & 0.0436 & 0.0437 \\
& HDFFM    & 0.1691 & 0.1694 & 0.0451 & 0.0451 \\
\addlinespace
\multirow{6}{*}{$10$}
& GTFAM    & 0.1657 & 0.1657 & 0.0431 & 0.0432 \\
& GCN      & 0.1667 & 0.1662 & 0.0436 & 0.0433 \\
& FLR      & 0.1800 & 0.1801 & 0.0509 & 0.0505 \\
& UFTS     & 0.1670 & 0.1668 & 0.0438 & 0.0437 \\
& HDFPCA   & 0.1680 & 0.1665 & 0.0445 & 0.0435 \\
& HDFFM    & 0.1696 & 0.1695 & 0.0454 & 0.0454 \\
\bottomrule
\end{tabular}
\end{table}

\begin{table}[!htb]
\centering
\caption{Test forecasting performance for Setting 3 with $p_{\mathrm{edge}}=0.5$, $N=100$, and $T=100$.}\label{tab:sim_dense_setting3}
\renewcommand{\arraystretch}{0.72}
\setlength{\tabcolsep}{26pt}
\small
\begin{tabular}{@{}llcccc@{}}
\toprule
& & \multicolumn{2}{c}{\textbf{MAFE}}
& \multicolumn{2}{c}{\textbf{MSFE}} \\
\cmidrule(lr){3-4}\cmidrule(lr){5-6}
Lag  & Method & Mean & Median & Mean & Median \\
\midrule
\multirow{6}{*}{$1$}
& GTFAM    & 0.1642 & 0.1643 & 0.0423 & 0.0422 \\
& GCN      & 0.1654 & 0.1655 & 0.0429 & 0.0430 \\
& FLR      & 0.1788 & 0.1791 & 0.0501 & 0.0501 \\
& UFTS     & 0.1652 & 0.1648 & 0.0428 & 0.0427 \\
& HDFPCA   & 0.1656 & 0.1652 & 0.0431 & 0.0428 \\
& HDFFM    & 0.1684 & 0.1685 & 0.0445 & 0.0445 \\
\addlinespace
\multirow{6}{*}{$3$}
& GTFAM    & 0.1643 & 0.1641 & 0.0424 & 0.0423 \\
& GCN      & 0.1652 & 0.1647 & 0.0429 & 0.0425 \\
& FLR      & 0.1788 & 0.1794 & 0.0501 & 0.0500 \\
& UFTS     & 0.1651 & 0.1647 & 0.0428 & 0.0425 \\
& HDFPCA   & 0.1656 & 0.1650 & 0.0431 & 0.0425 \\
& HDFFM    & 0.1684 & 0.1687 & 0.0446 & 0.0446 \\
\addlinespace
\multirow{6}{*}{$5$}
& GTFAM    & 0.1641 & 0.1637 & 0.0423 & 0.0421 \\
& GCN      & 0.1652 & 0.1649 & 0.0428 & 0.0429 \\
& FLR      & 0.1787 & 0.1783 & 0.0501 & 0.0499 \\
& UFTS     & 0.1649 & 0.1644 & 0.0427 & 0.0424 \\
& HDFPCA   & 0.1668 & 0.1652 & 0.0438 & 0.0428 \\
& HDFFM    & 0.1682 & 0.1683 & 0.0444 & 0.0443 \\
\addlinespace
\multirow{6}{*}{$10$}
& GTFAM    & 0.1638 & 0.1639 & 0.0421 & 0.0422 \\
& GCN      & 0.1646 & 0.1645 & 0.0426 & 0.0429 \\
& FLR      & 0.1783 & 0.1789 & 0.0498 & 0.0499 \\
& UFTS     & 0.1647 & 0.1641 & 0.0426 & 0.0424 \\
& HDFPCA   & 0.1658 & 0.1650 & 0.0432 & 0.0427 \\
& HDFFM    & 0.1677 & 0.1677 & 0.0442 & 0.0443 \\
\bottomrule
\end{tabular}
\end{table}

\begin{table}[!htb]
\centering
\caption{Test forecasting performance for Setting 4 with $p_{\mathrm{edge}}=0.5$, $N=100$, and $T=150$.}\label{tab:sim_dense_setting4}
\renewcommand{\arraystretch}{0.72}
\setlength{\tabcolsep}{26pt}
\small
\begin{tabular}{@{}llcccc@{}}
\toprule
& & \multicolumn{2}{c}{\textbf{MAFE}}
& \multicolumn{2}{c}{\textbf{MSFE}} \\
\cmidrule(lr){3-4}\cmidrule(lr){5-6}
Lag  & Method & Mean & Median & Mean & Median \\
\midrule
\multirow{6}{*}{$1$}
& GTFAM    & 0.1624 & 0.1623 & 0.0415 & 0.0414 \\
& GCN      & 0.1634 & 0.1635 & 0.0420 & 0.0420 \\
& FLR      & 0.1772 & 0.1766 & 0.0494 & 0.0491 \\
& UFTS     & 0.1634 & 0.1634 & 0.0420 & 0.0420 \\
& HDFPCA   & 0.1632 & 0.1631 & 0.0419 & 0.0418 \\
& HDFFM    & 0.1668 & 0.1668 & 0.0438 & 0.0437 \\
\addlinespace
\multirow{6}{*}{$3$}
& GTFAM    & 0.1625 & 0.1630 & 0.0415 & 0.0417 \\
& GCN      & 0.1635 & 0.1636 & 0.0421 & 0.0422 \\
& FLR      & 0.1774 & 0.1769 & 0.0494 & 0.0493 \\
& UFTS     & 0.1634 & 0.1637 & 0.0420 & 0.0422 \\
& HDFPCA   & 0.1633 & 0.1633 & 0.0419 & 0.0419 \\
& HDFFM    & 0.1668 & 0.1670 & 0.0438 & 0.0438 \\
\addlinespace
\multirow{6}{*}{$5$}
& GTFAM    & 0.1627 & 0.1631 & 0.0417 & 0.0417 \\
& GCN      & 0.1636 & 0.1636 & 0.0422 & 0.0422 \\
& FLR      & 0.1775 & 0.1772 & 0.0496 & 0.0495 \\
& UFTS     & 0.1635 & 0.1635 & 0.0421 & 0.0420 \\
& HDFPCA   & 0.1634 & 0.1634 & 0.0420 & 0.0420 \\
& HDFFM    & 0.1671 & 0.1671 & 0.0439 & 0.0440 \\
\addlinespace
\multirow{6}{*}{$10$}
& GTFAM    & 0.1627 & 0.1628 & 0.0417 & 0.0416 \\
& GCN      & 0.1635 & 0.1639 & 0.0421 & 0.0420 \\
& FLR      & 0.1777 & 0.1773 & 0.0496 & 0.0494 \\
& UFTS     & 0.1635 & 0.1635 & 0.0421 & 0.0420 \\
& HDFPCA   & 0.1636 & 0.1633 & 0.0421 & 0.0420 \\
& HDFFM    & 0.1672 & 0.1669 & 0.0440 & 0.0438 \\
\bottomrule
\end{tabular}
\end{table}

\begin{table}[!htb]
\centering
\caption{Test forecasting performance for Setting 5 with $p_{\mathrm{edge}}=0.1$, $N=50$, and $T=50$.}
\label{tab:sim_sparse_setting5}
\renewcommand{\arraystretch}{0.72}
\setlength{\tabcolsep}{26pt}
\small
\begin{tabular}{@{}llcccc@{}}
\toprule
& & \multicolumn{2}{c}{\textbf{MAFE}}
& \multicolumn{2}{c}{\textbf{MSFE}} \\
\cmidrule(lr){3-4}\cmidrule(lr){5-6}
Lag  & Method & Mean & Median & Mean & Median \\
\midrule
\multirow{6}{*}{$1$}
& GTFAM     & 0.1774 & 0.1764 & 0.0496 & 0.0487 \\
& GCN      & 0.1779 & 0.1765 & 0.0498 & 0.0491 \\
& FLR      & 0.1900 & 0.1895 & 0.0567 & 0.0561 \\
& UFTS     & 0.1806 & 0.1771 & 0.0515 & 0.0496 \\
& HDFPCA   & 0.1844 & 0.1793 & 0.0540 & 0.0505 \\
& HDFFM    & 0.1889 & 0.1820 & 0.0570 & 0.0517 \\
\addlinespace
\multirow{6}{*}{$3$}
& GTFAM     & 0.1786 & 0.1775 & 0.0503 & 0.0492 \\
& GCN      & 0.1785 & 0.1777 & 0.0502 & 0.0496 \\
& FLR      & 0.1912 & 0.1905 & 0.0575 & 0.0566 \\
& UFTS     & 0.1811 & 0.1784 & 0.0518 & 0.0502 \\
& HDFPCA   & 0.1845 & 0.1798 & 0.0541 & 0.0506 \\
& HDFFM    & 0.1885 & 0.1815 & 0.0569 & 0.0516 \\
\addlinespace
\multirow{6}{*}{$5$}
& GTFAM     & 0.1783 & 0.1767 & 0.0501 & 0.0490 \\
& GCN      & 0.1783 & 0.1776 & 0.0500 & 0.0494 \\
& FLR      & 0.1916 & 0.1906 & 0.0577 & 0.0561 \\
& UFTS     & 0.1855 & 0.1790 & 0.0564 & 0.0501 \\
& HDFPCA   & 0.1851 & 0.1822 & 0.0540 & 0.0521 \\
& HDFFM    & 0.1862 & 0.1834 & 0.0550 & 0.0525 \\
\addlinespace
\multirow{6}{*}{$10$}
& GTFAM     & 0.1776 & 0.1768 & 0.0498 & 0.0496 \\
& GCN      & 0.1779 & 0.1764 & 0.0500 & 0.0498 \\
& FLR      & 0.1905 & 0.1896 & 0.0570 & 0.0572 \\
& UFTS     & 0.1797 & 0.1779 & 0.0512 & 0.0506 \\
& HDFPCA   & 0.1873 & 0.1809 & 0.0560 & 0.0520 \\
& HDFFM    & 0.1886 & 0.1843 & 0.0566 & 0.0527 \\
\bottomrule
\end{tabular}
\end{table}

\begin{table}[!htb]
\centering
\caption{Test forecasting performance for Setting 6 with $p_{\mathrm{edge}}=0.1$, $N=50$, and $T=100$.}
\label{tab:sim_sparse_setting6}
\renewcommand{\arraystretch}{0.72}
\setlength{\tabcolsep}{26pt}
\small
\begin{tabular}{@{}llcccc@{}}
\toprule
& & \multicolumn{2}{c}{\textbf{MAFE}}
& \multicolumn{2}{c}{\textbf{MSFE}} \\
\cmidrule(lr){3-4}\cmidrule(lr){5-6}
Lag  & Method & Mean & Median & Mean & Median \\
\midrule
\multirow{6}{*}{$1$}
& GTFAM     & 0.1740 & 0.1731 & 0.0477 & 0.0469 \\
& GCN      & 0.1742 & 0.1729 & 0.0478 & 0.0467 \\
& FLR      & 0.1861 & 0.1853 & 0.0545 & 0.0539 \\
& UFTS     & 0.1761 & 0.1738 & 0.0490 & 0.0473 \\
& HDFPCA   & 0.1753 & 0.1739 & 0.0484 & 0.0476 \\
& HDFFM    & 0.1785 & 0.1769 & 0.0504 & 0.0491 \\
\addlinespace
\multirow{6}{*}{$3$}
& GTFAM     & 0.1742 & 0.1726 & 0.0479 & 0.0471 \\
& GCN      & 0.1744 & 0.1734 & 0.0480 & 0.0472 \\
& FLR      & 0.1860 & 0.1855 & 0.0545 & 0.0539 \\
& UFTS     & 0.1760 & 0.1734 & 0.0490 & 0.0474 \\
& HDFPCA   & 0.1759 & 0.1738 & 0.0489 & 0.0473 \\
& HDFFM    & 0.1775 & 0.1765 & 0.0498 & 0.0492 \\
\addlinespace
\multirow{6}{*}{$5$}
& GTFAM     & 0.1739 & 0.1735 & 0.0477 & 0.0473 \\
& GCN      & 0.1743 & 0.1744 & 0.0479 & 0.0477 \\
& FLR      & 0.1863 & 0.1865 & 0.0547 & 0.0545 \\
& UFTS     & 0.1763 & 0.1743 & 0.0491 & 0.0477 \\
& HDFPCA   & 0.1771 & 0.1750 & 0.0496 & 0.0483 \\
& HDFFM    & 0.1788 & 0.1775 & 0.0506 & 0.0498 \\
\addlinespace
\multirow{6}{*}{$10$}
& GTFAM     & 0.1745 & 0.1733 & 0.0479 & 0.0471 \\
& GCN      & 0.1747 & 0.1736 & 0.0480 & 0.0470 \\
& FLR      & 0.1863 & 0.1854 & 0.0546 & 0.0540 \\
& UFTS     & 0.1767 & 0.1743 & 0.0493 & 0.0477 \\
& HDFPCA   & 0.1768 & 0.1743 & 0.0495 & 0.0473 \\
& HDFFM    & 0.1831 & 0.1771 & 0.0545 & 0.0490 \\
\bottomrule
\end{tabular}
\end{table}

\begin{table}[!htb]
\centering
\caption{Test forecasting performance for Setting 7 with $p_{\mathrm{edge}}=0.1$, $N=100$, and $T=100$.}
\label{tab:sim_sparse_setting7}
\renewcommand{\arraystretch}{0.72}
\setlength{\tabcolsep}{26pt}
\small
\begin{tabular}{@{}llcccc@{}}
\toprule
& & \multicolumn{2}{c}{\textbf{MAFE}}
& \multicolumn{2}{c}{\textbf{MSFE}} \\
\cmidrule(lr){3-4}\cmidrule(lr){5-6}
Lag  & Method & Mean & Median & Mean & Median \\
\midrule
\multirow{6}{*}{$1$}
& GTFAM     & 0.1663 & 0.1662 & 0.0434 & 0.0433 \\
& GCN      & 0.1672 & 0.1670 & 0.0440 & 0.0438 \\
& FLR      & 0.1809 & 0.1810 & 0.0512 & 0.0509 \\
& UFTS     & 0.1673 & 0.1668 & 0.0440 & 0.0437 \\
& HDFPCA   & 0.1682 & 0.1672 & 0.0445 & 0.0439 \\
& HDFFM    & 0.1704 & 0.1702 & 0.0456 & 0.0454 \\
\addlinespace
\multirow{6}{*}{$3$}
& GTFAM     & 0.1663 & 0.1659 & 0.0434 & 0.0432 \\
& GCN      & 0.1672 & 0.1672 & 0.0440 & 0.0439 \\
& FLR      & 0.1812 & 0.1816 & 0.0514 & 0.0514 \\
& UFTS     & 0.1673 & 0.1672 & 0.0440 & 0.0437 \\
& HDFPCA   & 0.1695 & 0.1673 & 0.0455 & 0.0439 \\
& HDFFM    & 0.1702 & 0.1702 & 0.0455 & 0.0456 \\
\addlinespace
\multirow{6}{*}{$5$}
& GTFAM     & 0.1662 & 0.1662 & 0.0434 & 0.0435 \\
& GCN      & 0.1671 & 0.1668 & 0.0439 & 0.0438 \\
& FLR      & 0.1810 & 0.1810 & 0.0514 & 0.0516 \\
& UFTS     & 0.1678 & 0.1674 & 0.0443 & 0.0439 \\
& HDFPCA   & 0.1694 & 0.1672 & 0.0452 & 0.0442 \\
& HDFFM    & 0.1703 & 0.1702 & 0.0455 & 0.0454 \\
\addlinespace
\multirow{6}{*}{$10$}
& GTFAM     & 0.1656 & 0.1659 & 0.0431 & 0.0432 \\
& GCN      & 0.1664 & 0.1671 & 0.0436 & 0.0438 \\
& FLR      & 0.1801 & 0.1802 & 0.0510 & 0.0511 \\
& UFTS     & 0.1664 & 0.1663 & 0.0435 & 0.0435 \\
& HDFPCA   & 0.1674 & 0.1668 & 0.0441 & 0.0440 \\
& HDFFM    & 0.1715 & 0.1701 & 0.0465 & 0.0454 \\
\bottomrule
\end{tabular}
\end{table}


\begin{table}[!htb]
\centering
\caption{Test forecasting performance for Setting 8 with $p_{\mathrm{edge}}=0.1$, $N=100$, and $T=150$.}
\label{tab:sim_sparse_setting8}
\renewcommand{\arraystretch}{0.72}
\setlength{\tabcolsep}{26pt}
\small
\begin{tabular}{@{}llcccc@{}}
\toprule
& & \multicolumn{2}{c}{\textbf{MAFE}}
& \multicolumn{2}{c}{\textbf{MSFE}} \\
\cmidrule(lr){3-4}\cmidrule(lr){5-6}
Lag  & Method & Mean & Median & Mean & Median \\
\midrule
\multirow{6}{*}{$1$}
& GTFAM     & 0.1645 & 0.1643 & 0.0426 & 0.0425 \\
& GCN      & 0.1656 & 0.1652 & 0.0431 & 0.0431 \\
& FLR      & 0.1791 & 0.1788 & 0.0504 & 0.0502 \\
& UFTS     & 0.1656 & 0.1651 & 0.0432 & 0.0430 \\
& HDFPCA   & 0.1654 & 0.1651 & 0.0430 & 0.0429 \\
& HDFFM    & 0.1689 & 0.1688 & 0.0449 & 0.0448 \\
\addlinespace
\multirow{6}{*}{$3$}
& GTFAM     & 0.1647 & 0.1643 & 0.0427 & 0.0425 \\
& GCN      & 0.1656 & 0.1656 & 0.0432 & 0.0431 \\
& FLR      & 0.1796 & 0.1791 & 0.0507 & 0.0504 \\
& UFTS     & 0.1657 & 0.1653 & 0.0432 & 0.0431 \\
& HDFPCA   & 0.1655 & 0.1652 & 0.0431 & 0.0430 \\
& HDFFM    & 0.1690 & 0.1692 & 0.0449 & 0.0448 \\
\addlinespace
\multirow{6}{*}{$5$}
& GTFAM     & 0.1647 & 0.1644 & 0.0427 & 0.0426 \\
& GCN      & 0.1656 & 0.1654 & 0.0432 & 0.0430 \\
& FLR      & 0.1795 & 0.1793 & 0.0507 & 0.0505 \\
& UFTS     & 0.1657 & 0.1657 & 0.0433 & 0.0432 \\
& HDFPCA   & 0.1654 & 0.1654 & 0.0431 & 0.0431 \\
& HDFFM    & 0.1690 & 0.1688 & 0.0450 & 0.0449 \\
\addlinespace
\multirow{6}{*}{$10$}
& GTFAM     & 0.1647 & 0.1645 & 0.0428 & 0.0425 \\
& GCN      & 0.1658 & 0.1656 & 0.0433 & 0.0431 \\
& FLR      & 0.1796 & 0.1796 & 0.0507 & 0.0504 \\
& UFTS     & 0.1658 & 0.1654 & 0.0433 & 0.0432 \\
& HDFPCA   & 0.1655 & 0.1653 & 0.0432 & 0.0430 \\
& HDFFM    & 0.1692 & 0.1689 & 0.0451 & 0.0449 \\
\bottomrule
\end{tabular}
\end{table}

\begin{figure}[!htbp]
\centering
\begin{subfigure}{0.98\textwidth}
    \centering
    \includegraphics[width=\textwidth]{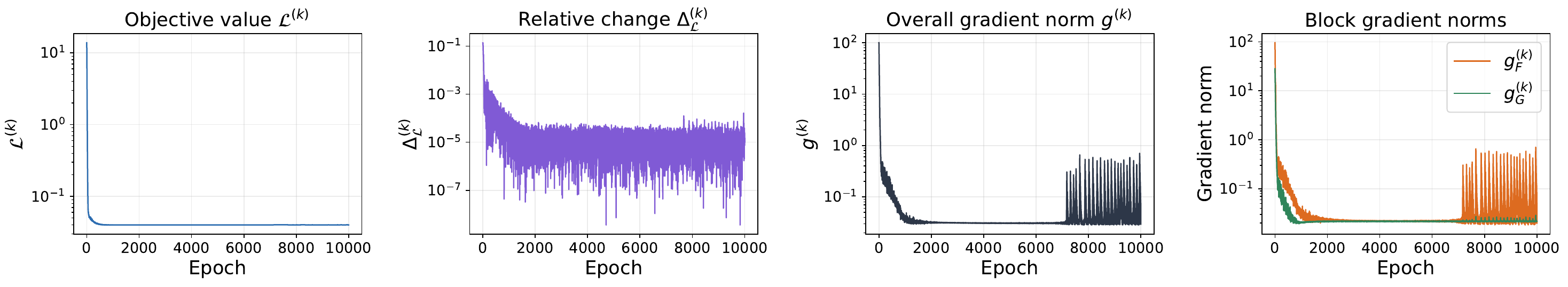}
\end{subfigure}
\begin{subfigure}{0.98\textwidth}
    \centering
    \includegraphics[width=\textwidth]{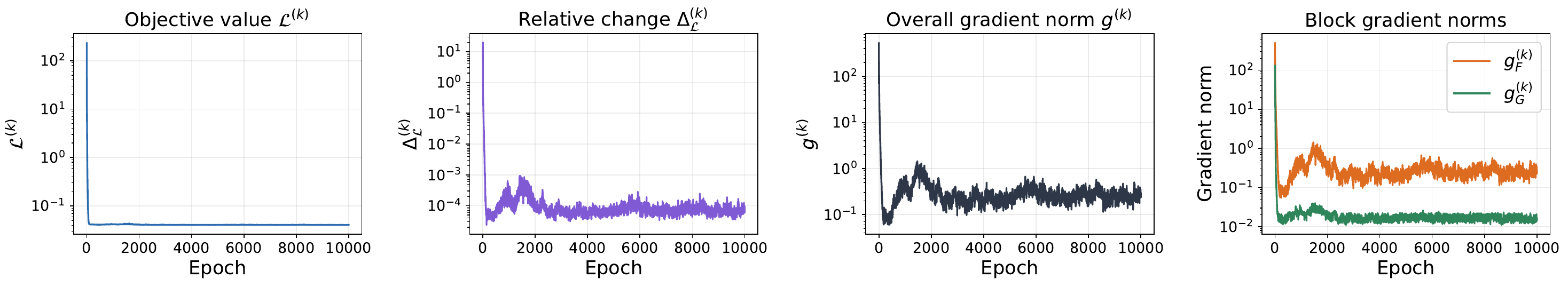}
\end{subfigure}
\caption{\small Convergence diagnostics for GTFAM. The panels report the objective value $\mathcal{L}^{(k)}$, the relative objective change $\Delta_{\mathcal{L}}^{(k)}$, the overall gradient norm $g^{(k)}$, and the two block-specific gradient norms $g_F^{(k)}$ and $g_G^{(k)}$ over 10000 training epochs. The top panel shows one representative simulated dataset, while the bottom panel summarizes the median convergence trajectory across 100 Monte Carlo replications.}
\label{fig:fgtemp_convergence}
\end{figure}

Following the convergence diagnostics introduced in Section~\ref{sec:convergence}, Figure~\ref{fig:fgtemp_convergence} displays the optimization trajectories of GTFAM in the simulation study. The objective value and relative objective change decrease and stabilize during training, while the gradient norms show an overall downward trend with some fluctuations.

\newpage
\section{Japanese Mortality Application Results}\label{sec:supp_application}

Table~\ref{tab:japan_results} reports the test forecasting performance for the Japanese mortality application at lags $l=1,3,5,10$. For each method and lag, performance is summarized by the mean and median MAFE and MSFE across the 47 prefectures.  

\begin{table}[!htb]
\centering
\caption{Test forecasting performance for the Japanese mortality data at lags $l=1,3,5,10$.}
\label{tab:japan_results}
\renewcommand{\arraystretch}{1}
\setlength{\tabcolsep}{28pt}
\small
\begin{tabular}{@{}llcccc@{}}
\toprule
& & \multicolumn{2}{c}{\textbf{MAFE}}
& \multicolumn{2}{c}{\textbf{MSFE}} \\
\cmidrule(lr){3-4}\cmidrule(lr){5-6}
Lag & Method & Mean & Median & Mean & Median \\
\midrule
\multirow{6}{*}{$1$}
& GTFAM    & 0.0457 & 0.0438 & 0.0044 & 0.0040 \\
& GCN      & 0.0518 & 0.0477 & 0.0050 & 0.0043 \\
& FLR      & 0.0842 & 0.0846 & 0.0119 & 0.0118 \\
& UFTS     & 0.0558 & 0.0520 & 0.0059 & 0.0050 \\
& HDFPCA   & 0.0557 & 0.0558 & 0.0059 & 0.0053 \\
& HDFFM    & 0.0592 & 0.0578 & 0.0073 & 0.0065 \\
\addlinespace
\multirow{6}{*}{$3$}
& GTFAM    & 0.0473 & 0.0462 & 0.0048 & 0.0044 \\
& GCN      & 0.0502 & 0.0481 & 0.0050 & 0.0046 \\
& FLR      & 0.0782 & 0.0781 & 0.0105 & 0.0102 \\
& UFTS     & 0.0552 & 0.0524 & 0.0057 & 0.0048 \\
& HDFPCA   & 0.0525 & 0.0516 & 0.0050 & 0.0047 \\
& HDFFM    & 0.0550 & 0.0529 & 0.0062 & 0.0056 \\
\addlinespace
\multirow{6}{*}{$5$}
& GTFAM    & 0.0511 & 0.0495 & 0.0055 & 0.0049 \\
& GCN      & 0.0531 & 0.0525 & 0.0054 & 0.0049 \\
& FLR      & 0.0751 & 0.0740 & 0.0099 & 0.0094 \\
& UFTS     & 0.0600 & 0.0568 & 0.0066 & 0.0056 \\
& HDFPCA   & 0.0771 & 0.0782 & 0.0093 & 0.0090 \\
& HDFFM    & 0.0794 & 0.0786 & 0.0101 & 0.0099 \\
\addlinespace
\multirow{6}{*}{$10$}
& GTFAM    & 0.0547 & 0.0476 & 0.0080 & 0.0043 \\
& GCN      & 0.0506 & 0.0492 & 0.0046 & 0.0045 \\
& FLR      & 0.0975 & 0.0965 & 0.0185 & 0.0183 \\
& UFTS     & 0.0603 & 0.0577 & 0.0061 & 0.0056 \\
& HDFPCA   & 0.0669 & 0.0644 & 0.0070 & 0.0067 \\
& HDFFM    & 0.0697 & 0.0695 & 0.0079 & 0.0078 \\
\bottomrule
\end{tabular}
\end{table}

\clearpage

\def\UrlFont{\tt}
\bibliographystyle{agsm}
\bibliography{references}